%% file: Draft.tex
\documentclass[11pt,final]{article}
\pdfoutput=1
\usepackage{JVnotes}
\usepackage{braket}
\usepackage{pgfplots}
\pgfplotsset{compat=1.18}
\usepgfplotslibrary{groupplots}

\input{Local-macros}

\title{The sound of R\'enyi growth}
\author[a]{Julio Virrueta}

\affiliation[a]{
	Theoretisch-Physikalisches Institut, Friedrich-Schiller-Universit\"at Jena, Max-Wien-Platz 1, D-07743 Jena, Germany
}

\emailAdd{julio.virrueta@uni-jena.de}

\abstract{After a global quench the entanglement entropy of a holographic plasma grows linearly in time, at a rate set by the entanglement velocity $v_E$. We ask whether the R\'enyi entropies grow at the same rate, and we answer this question at first order in $n-1$, where the R\'enyi entropies are fixed by the capacity of entanglement, the variance of the area of the extremal surface. For the thermofield double the R\'enyi entanglement velocity decreases with $n$ in every dimension $d\geq3$. The capacity receives a universal contribution from long-wavelength sound, which is fixed by hydrodynamics. We describe these results by a first-order R\'enyi membrane, in which sound couples distant parts of the membrane. For a strip, sound couples the two edges and, in the thermofield double, the two copies of the strip, and it changes the time at which the R\'enyi entropies saturate. The sound contribution makes these results depend on the state through its long-wavelength fluctuations, and the slope is negative for every state with local hydrodynamic fluctuations when $d\geq6$. Finally, we conjecture the form of the membrane at finite $n$.}

\keywords{AdS-CFT Correspondence, Black Holes, Holography and Hydrodynamics}

\begin{document}
\maketitle

\section{Introduction}
\label{sec:Intro}

The growth of entanglement after a quantum quench is one of the simplest characterizations of how an isolated quantum system reaches thermal equilibrium. A system prepared in a state with little entanglement, and then left to evolve, becomes locally indistinguishable from a thermal state, and the entropy of a subregion is the quantity which records this process. For a large region the entanglement entropy grows linearly in time, at a rate fixed by the entanglement velocity $v_E$, until it saturates at its thermal value \cite{Calabrese:2005in,Hartman:2013qma,Liu:2013iza}.

In systems with quasiparticles the linear growth is explained by the propagation of entangled pairs \cite{Calabrese:2005in}. Chaotic systems, in contrast, have no quasiparticles, and for them the growth of entanglement on large scales is described by a membrane in spacetime, whose tension depends on its local velocity \cite{Jonay:2018yei,Zhou:2018myl,Mezei:2018jco}. In holographic theories this membrane is the large-scale description of the extremal surface \cite{Hubeny:2007xt} which computes the entropy and which penetrates the black brane \cite{Hartman:2013qma,Liu:2013iza,Mezei:2018jco,Mezei:2019zyt}.

The entanglement entropy is one member of the family of R\'enyi entropies $S_n$, and there are several reasons to ask how the other members of the family grow. The first reason is that the second R\'enyi entropy is the quantity which experiments measure. It has been obtained from the interference of two copies of a many-body state of cold atoms \cite{Islam:2015mom}, also after a quench \cite{Kaufman:2016mif}, and from randomized measurements on trapped ions \cite{Brydges:2019wut}. The second reason is that the dependence of $S_n$ on $n$ contains the spectrum of the reduced density matrix, of which the entanglement entropy is a single moment.

The third reason is that the R\'enyi entropies with $n\neq1$ are more sensitive than the entanglement entropy to the fluctuations of conserved densities. In lattice models with a diffusive conserved charge, for instance, the R\'enyi entropies with $n>1$ grow only as $\sqrt t$, while the entanglement entropy grows linearly \cite{Rakovszky:2019oht,Huang:2019hts}. In random circuits and in Brownian models the R\'enyi entropies are described by membranes of their own \cite{Zhou:2018myl,Zhou:2019pob,Vardhan:2024wxb}, and in the Brownian SYK chain the tension and the entanglement velocity depend on $n$ \cite{Mezei:2025fcd}.

In two-dimensional CFTs, on the other hand, the R\'enyi entropies of two intervals are incompatible with a membrane description \cite{Asplund:2015eha,Mezei:2018jco}. For these theories a generalized membrane, with an additional degree of freedom on its worldline, was derived holographically in \cite{Jiang:2024tdj}. It describes the entanglement and the reflected entropy, while the R\'enyi entropies were not considered there.

In holographic theories the R\'enyi entropies are much less understood than the entanglement entropy. They are computed by cosmic branes, which backreact on the geometry \cite{Dong:2016fnf}, and in a time-dependent state by replicated real-time geometries \cite{Dong:2016hjy,Colin-Ellerin:2020mva}. Backreacted branes have been found for static states at high energy density \cite{Dong:2018lsk}. Holographic membrane theories, in turn, have been derived for the entanglement entropy \cite{Mezei:2018jco,Mezei:2019zyt} and, in two dimensions, for the reflected entropy \cite{Jiang:2024tdj}, but not for the R\'enyi entropies.

The R\'enyi membranes of random circuits and Brownian models mentioned above, whose tension depends on $n$ in the Brownian SYK chain, suggest that the same may happen in holography. To our knowledge, however, whether the R\'enyi entropies of a holographic plasma in $d>2$ grow with a velocity which depends on $n$, as was anticipated in \cite{Mezei:2016wfz}, has not been computed.

In this paper we answer this question at first order in $n-1$. At this order the cosmic brane \cite{Dong:2016fnf} affects the R\'enyi entropies only through the change of the metric on the unperturbed extremal surface, and they are fixed by the capacity of entanglement, which holographically is the variance of the area of the extremal surface \cite{Nakaguchi:2016zqi,DeBoer:2018kvc,Held:2024qcl}. Our problem is therefore to evaluate the two-point function of the area of the late-time extremal surface of \cite{Hartman:2013qma}.

As we shall see, the answer is controlled by the propagation of sound in the plasma. At first order in $n-1$ the entanglement entropy and the capacity are both properties of the same extremal surface, but they probe it in different ways. The growth rate of the entropy is the area of the unperturbed surface, and the speed of sound plays no role in it. The capacity is the variance of the area, and the area of the part of the surface which lies inside the horizon follows the local entropy density of the plasma. It therefore fluctuates with the energy density, whose fluctuations at long wavelengths propagate as sound waves.

The thermal energy fluctuations which a sound wave carries grow as $1/c_s^2$, where $c_s$ is the speed of sound. The time which the wave spends on the surface grows as $1/c_s$, so that sound contributes to the growth rate of the capacity a term proportional to $1/c_s^3$. This term is fixed by hydrodynamics, and for $d\geq4$ it alone makes the R\'enyi entropies with $n>1$ grow more slowly than their thermal density would suggest. The growth of the R\'enyi entropies is thus sensitive to the propagation of sound, while that of the entanglement entropy is not.

The part of this surface which grows with time lies inside the horizon, so that we need the Hartle--Hawking two-point function of the metric perturbations between points inside the horizon. We describe the perturbations by the Kodama--Ishibashi master field \cite{Kodama:2003jz}, in the form of \cite{He:2022jnc}, in ingoing coordinates, and the gradient expansion of that reference gives us the hydrodynamic part of the two-point function. The mode form of the two-point function between interior points is known for asymptotically flat black holes \cite{Lanir:2017oia}. We rederive it for the black brane as an analytic continuation of the propagator of the gravitational Schwinger--Keldysh geometry \cite{Glorioso:2018mmw,Jana:2020vyx}.

\paragraph{Summary of results.} We define the R\'enyi entanglement velocity $v_E^{(n)}$ by normalizing the growth rate of $S_n$ of a half-space by the thermal R\'enyi entropy density, and write $v_E^{(n)}=v_E[1+a\,(n-1)+\dots]$. Our main results are the following.
\begin{enumerate}
\item For the thermofield double the slope is negative in every dimension $d\geq3$, so that the R\'enyi entanglement velocity decreases with $n$. We find $a\approx-0.523$ in $d=3$ and $a\approx-1.306$ in $d=4$. The slope is $a=(d-1-R)/2$, where $R$ is the growth rate of the capacity in units of that of the entropy. The rate $R$ is an integral over momenta of the two-point function of the area density of the surface, which we evaluate for $d=3,\dots,10$, and for $d\geq4$ the sign of $a$ follows from a closed-form contribution alone (\cref{sec:Results}).
\item The growth rate of the capacity has two parts, $R=R_0+\Delta R$. The first is a zero-frequency part, which comes from the fluctuations of the metric at wavelengths of order $\beta$. It depends on the full dynamics of the metric perturbations of the black brane at the thermal scale, and we evaluate it numerically from their static solutions inside the horizon. The second is a sound term,
\begin{equation}
\Delta R=\frac{v_E}{c_s^3}=v_E\,(d-1)^{3/2}\,,
\end{equation}
which comes from long-wavelength sound waves crossing the surface. It is fixed by hydrodynamics, the universal description of the plasma at long wavelengths, through the speed of sound and the size of the thermal energy fluctuations, and it is lost if the limit of zero frequency is taken before the integral over momenta. In $d=3$ we reproduce it from the full gravitational two-point function, without the gradient expansion (\cref{sec:Results}).
\item On large scales the R\'enyi entropy at first order in $n-1$ is given by a membrane with a corrected local tension, plus a bilocal term in which sound couples distant parts of the membrane. For a planar membrane the first-order tension diverges at the speed of sound, where the expansion in $n-1$ ceases to be uniform, and it takes its von Neumann value at the butterfly velocity (\cref{sec:Membrane}).
\item For a strip in the thermofield double, sound couples the two edges of the strip once it has crossed the strip, at $t_*=\ell_A/2c_s$, and until then it correlates the energies of the two copies of the strip. In $d=3$ sound crosses the strip before its entropy saturates. It changes the growth rate of $S_n$ and delays its saturation, $t_s^{(n)}\approx t_s[1+0.550\,(n-1)]$. The window in which this happens is narrow, and the scaling limit is reached only for strips much wider than the thermal length. For $d\geq4$ the entropy saturates before $t_*$, and the correlation of the two copies lowers the saturated value of $S_n$ until $t_*$. The R\'enyi entropies with $n>1$ then saturate later than the entanglement entropy, though earlier than the R\'enyi entanglement velocity alone would imply, and they reach their final value only at $t_*$ (\cref{sec:Strip}).
\item The sound term depends on the state through its long-wavelength energy and momentum fluctuations, which multiply it by a factor $\sigma$, the size of these fluctuations in units of the thermal ones, in the velocity, in the membrane and in the strip. The slope is negative for the quench modeled by a tensionless end-of-the-world brane, and for chaotic eigenstates at times short compared with the time sound takes to cross the system. For $d\geq6$ it is negative for every state which thermalizes locally and whose long-wavelength fluctuations are described by linear hydrodynamics. For $d\leq5$ it can be positive only if these fluctuations are smaller than about half of the thermal ones in $d=3$, and much smaller for $d=4,5$ (\cref{sec:States}).
\end{enumerate}
These results are at first order in $n-1$ and at leading order in $G_N$, and they do not determine the second R\'enyi entropy. In \cref{sec:Discussion} we conjecture a form of the R\'enyi membrane at finite $n$ which reproduces all of them.

In the two settings closest to ours, two-dimensional CFTs and free fields, the slope vanishes. In two-dimensional CFTs the capacity and the entropy grow at the same rate after a global quench \cite{DeBoer:2018kvc}, which in our language is $a=0$. Free scalar fields in $d>2$ also have $a=0$, since their R\'enyi entropies after a global quench follow the quasiparticle picture with velocities which do not depend on $n$ \cite{Cotler:2016acd}, and in $d=3$ the capacity follows the same picture \cite{Andrzejewski:2025rbi}.

In interacting systems without holography the R\'enyi entropies do not, in general, grow at a rate set by $s_n$ and a single velocity. In random circuits the entanglement velocity depends on $n$ \cite{Zhou:2018myl}, and so do the tension and the velocity in the Brownian SYK chain \cite{Mezei:2025fcd}. In the SYK chain the R\'enyi entropies with $n>1$ saturate below the thermal R\'enyi densities \cite{Gu:2017njx}, and in interacting integrable models the slopes of the R\'enyi entropies are not given by the quasiparticle picture \cite{Bertini:2022yan}. The nonzero slope which we find for the holographic plasma is likewise an effect of interactions. The replica manifold at first order in $n-1$ was constructed in \cite{Chua:2025vig} for a surface on a cut of the horizon, where it is related to pole skipping, but that construction does not evaluate an area or its variance.

\paragraph{Organization.} In \cref{sec:Setup} we define the R\'enyi entanglement velocity, we review the capacity as the variance of the area, and we reduce the problem to the two-point function of the area density inside the horizon. In \cref{sec:KI} we describe the sound channel of the metric perturbations in ingoing coordinates and the area density of the surface, and in \cref{sec:Interior} we obtain the two-point function inside the horizon. We evaluate the growth rate for the thermofield double in \cref{sec:Results}.

We then turn to large scales. In \cref{sec:Membrane} we formulate the first-order R\'enyi membrane, and in \cref{sec:Strip} we apply it to a strip. In \cref{sec:States} we discuss how these results depend on the state, and we conclude in \cref{sec:Discussion} with the conjecture for finite $n$ and with open questions. In the appendices we first describe the gauge transformations of the area density (\cref{app:Gauge}), and we derive the coupling of the area to sound from the boosted black brane (\cref{app:BoostedBrane}). We then compare the interior two-point function with \cite{Lanir:2017oia} and test it against an exact propagator (\cref{app:Rule}). The legs of the surface and the locality of the zero-frequency part are treated in \cref{app:Legs,app:Locality}, and the numerical methods are described in \cref{app:Numerics}.

\section{Set-up}
\label{sec:Setup}

\subsection{R\'enyi entropies after a quench}
\label{sec:RenyiVelocity}

We consider a CFT$_d$ with $d>2$ dual to Einstein gravity in AdS$_{d+1}$, with $\LAdS=1$. We study two closely related time-dependent states. The first is the thermofield double of two copies of the CFT at temperature $T$, evolved with equal times $t$ on the two sides \cite{Hartman:2013qma}. The second is a global quench, the state $e^{-iHt}e^{-\beta_0H/4}\ket B$ prepared from a boundary state \cite{Calabrese:2005in}, which thermalizes to a temperature $T$. The bulk dual of this state is one half of the two-sided black brane, cut along an end-of-the-world brane \cite{Hartman:2013qma}. In both cases the region $A$ is a half-space, $x>0$, in each copy of the thermofield double and in the single copy of the quench, whose boundary $\partial A$ is a plane of area $\text{Area}(\partial A)$.

The R\'enyi entropies of $A$ are $S_n=\frac1{1-n}\log\text{Tr}\rho_A^n$, and the entanglement entropy is $S=\lim_{n\to1}S_n$. At late times the entanglement entropy grows linearly \cite{Hartman:2013qma,Liu:2013iza,Liu:2013qca},
\begin{equation}\label{eq:vEDef}
\partial_tS=v_E\,s\,\text{Area}(\partial A)\,,
\end{equation}
where $s$ is the entropy density of the final thermal state. We define the R\'enyi entanglement velocity $v_E^{(n)}$ by
\begin{equation}\label{eq:RenyiVelocityDef}
\partial_tS_n=v_E^{(n)}\,s_n\,\text{Area}(\partial A)\,,
\end{equation}
where $s_n$ is the R\'enyi entropy density of the Gibbs state at the final temperature, as is done for SYK chains \cite{Gu:2017njx}. In integrable models the growth of the R\'enyi entropies is likewise compared with the stationary R\'enyi density \cite{Bertini:2022yan}. For a CFT on flat space, inserting $s\propto T^{d-1}$ in the thermal R\'enyi entropy of \cite{Baez:2011upp,Hung:2011nu} gives
\begin{equation}\label{eq:snOvers}
\frac{s_n}{s}=\frac{n-n^{1-d}}{d\,(n-1)}=1-\frac{d-1}{2}(n-1)+O\big((n-1)^2\big)\,.
\end{equation}
The question we address is whether $v_E^{(n)}$ depends on $n$. We expand
\begin{equation}\label{eq:aDef}
v_E^{(n)}=v_E\big[1+a\,(n-1)+O\big((n-1)^2\big)\big]\,,
\end{equation}
and our aim is to compute the slope $a$.

The normalization of \cref{eq:RenyiVelocityDef} by the canonical density $s_n$ is a convention, since the physical quantity is $\partial_tS_n$. It is, however, the natural convention for the states we consider, for the following reason. R\'enyi entropies with $n\neq1$ are sensitive to the energy fluctuations of the state. For an energy eigenstate, for instance, the R\'enyi densities of a region which is a finite fraction of the system differ from the canonical ones \cite{Lu:2017tbo,Dymarsky:2016ntg}. For pure states whose energy variance is canonical, such as the canonical thermal pure quantum states, the volume-law coefficients of the R\'enyi entropies agree with the canonical ones \cite{Lu:2017tbo}.

The thermofield double, whose reduced state on each side is exactly thermal, is of the second kind, and our region is a half-space of an infinite system.\footnote{In the SYK chain the R\'enyi entropies of the thermofield double saturate below their thermal values at low temperature, and it has been suggested that the same may happen for near-extremal horizons \cite{Gu:2017njx}. Our black brane is far from extremality.} A global quench is of the second kind when its long-wavelength energy fluctuations equal the thermal ones. In \cref{sec:States} we find that they differ from the thermal ones by the factor $\sigma=1/(\beta_0T)$, which equals one for the quench modeled by a tensionless end-of-the-world brane, and that for $\sigma\neq1$ the saturated R\'enyi entropies differ from those of the Gibbs state at order $n-1$. We confirm in \cref{sec:Membrane} that a surface which runs along the horizon indeed carries the density $s_n$ at first order in $n-1$.

\subsection{The capacity of entanglement}
\label{sec:Capacity}

At first order in $n-1$ the R\'enyi entropies are fixed by the capacity of entanglement \cite{Nakaguchi:2016zqi,DeBoer:2018kvc},
\begin{equation}\label{eq:CapacityDef}
C\equiv-\partial_n\Sref_n\big|_{n=1}=\braket{K^2}-\braket K^2\,,\qquad K\equiv-\log\rho_A\,,\qquad \Sref_n\equiv n^2\partial_n\Big(\frac{n-1}nS_n\Big)\,,
\end{equation}
where $K$ is the modular Hamiltonian of the region and $\Sref_n$ is the refined R\'enyi entropy \cite{Dong:2016fnf}. In terms of the capacity,
\begin{equation}\label{eq:FirstOrderRenyi}
S_n=S-\frac{n-1}2\,C+O\big((n-1)^2\big)\,.
\end{equation}
Taking the time derivative of \cref{eq:FirstOrderRenyi} and using \cref{eq:RenyiVelocityDef,eq:snOvers,eq:aDef}, the problem reduces to a single number,
\begin{equation}\label{eq:RDef}
R\equiv\frac{\partial_tC}{\partial_tS}\,,\qquad a=\frac{d-1-R}2\,.
\end{equation}
If $v_E^{(n)}$ does not depend on $n$ at first order, then $R=d-1$, and the whole dependence of the growth on $n$ comes from the thermal density $s_n$. The general inequalities obeyed by the R\'enyi entropies, however, do not decide the question. Applied to the linear growth at $n=1$, the inequalities $\partial_nS_n\leq0$ and $\partial_n^2((n-1)S_n)\leq0$ \cite{Hung:2011nu} require only $R\geq0$, and the value $a=0$ lies in the interior of the allowed range.

Let us now review how the capacity is computed holographically. In a state with a moment of time-reflection symmetry the refined R\'enyi entropy is the area of a cosmic brane of tension $(n-1)/(4nG_N)$, which backreacts on the geometry \cite{Dong:2016fnf}, $\Sref_n=\Area_n/4G_N$. At first order in $n-1$ the brane is the Ryu--Takayanagi surface \cite{Ryu:2006bv}, as follows from the Einstein equations at leading order in $n-1$ \cite{Lewkowycz:2013nqa}. Since this surface is extremal, a change of its embedding does not change its area, and only the response of the metric to the tension contributes. Expressed through the graviton propagator, this response is a double integral over the surface \cite{Nakaguchi:2016zqi}, which \cite{DeBoer:2018kvc} interprets as the variance of the area operator when the metric is regarded as a fluctuating bulk field.

In a time-dependent state the brane is replaced by the fixed-point set of the replica symmetry in a replicated real-time geometry \cite{Dong:2016hjy,Colin-Ellerin:2020mva}, and the statement at first order in $n-1$ follows from the formulation of \cite{Held:2024qcl}. In that formulation $\text{Tr}\rho_A^n$ is obtained by gluing $n$ copies of the bulk wavefunction and of its conjugate around the extremal surface, and the corners which the glued copies form at the surface contribute a factor $e^{-(n-1)\Area/4G_N}$, without the assumption of replica symmetry or of a moment of time-reflection symmetry. In the real-time path integral the same factor comes from the curvature at the splitting surface \cite{Colin-Ellerin:2020mva}, and the two formulations agree to all orders in the semiclassical approximation \cite{Held:2024qcl}. When the wavefunction factorizes into a function of the area and functions of the remaining data, the R\'enyi entropies depend only on the distribution of the area (see also \cite{Penington:2024jmt}). For a Gaussian distribution of $\Area/4G_N$ with mean $\bar\Area/4G_N$ and variance $\sigma_\Area^2$ the formula of \cite{Held:2024qcl} gives, as in their example in Jackiw--Teitelboim gravity,
\begin{equation}\label{eq:GaussianRenyi}
S_n=\frac{\bar\Area}{4G_N}-\frac{n-1}{2n}\,\sigma_\Area^2+O(\log\sigma_\Area^2)\,.
\end{equation}
Comparing with \cref{eq:FirstOrderRenyi}, at leading order in $G_N$ the capacity is the variance of the area,
\begin{equation}\label{eq:CapacityVariance}
C=\frac{\braket{\Area^2}-\braket\Area^2}{(4G_N)^2}\,.
\end{equation}
Three remarks on the validity of \cref{eq:CapacityVariance} are in order. First, the factorization of the wavefunction is a simplifying assumption of \cite{Held:2024qcl}. Without it the remaining data contribute through the R\'enyi entropy of the bulk fields at fixed area \cite{Held:2024qcl,Dong:2018seb,Akers:2018fow}, which is of order $G_N^0$, while the capacity is of order $1/G_N$.

Second, the derivation requires a unique extremal surface. Near a transition between competing extremal surfaces the corrections are enhanced to order $G_N^{-1/2}$, in a window around the transition in which the areas of the competing surfaces differ by amounts of order $\sqrt{G_N}$ \cite{Marolf:2020vsi} (see also \cite{Dong:2020iod}). This does not happen for the half-space at late times. It does occur, however, when a finite region saturates, as for the strip of \cref{sec:Strip}, and there our first-order treatment applies outside that window.

Third, we take the limit $G_N\to0$ before the limit $n\to1$, so that our results describe $S_n$ at small but fixed $n-1$. The two limits do not commute in general \cite{Dong:2023xxe}, and the order can matter when saddles other than the one continued from $n=1$ contribute. When two replica saddles exchange dominance within $O(G_N)$ of $n=1$, for instance, the capacity is at least of order the square of the entropy \cite{Bao:2026jjl}. We expect such saddles to appear only at finite $n-1$. For semiclassical states, whose areas fluctuate by amounts of order $\sqrt{G_N}$ \cite{Dong:2023xxe}, our order then gives the expansion of the leading semiclassical answer around $n=1$.

To evaluate \cref{eq:CapacityVariance} we write the metric as the background plus a fluctuating perturbation $h_{MN}$. At first order the area changes by
\begin{equation}\label{eq:AreaDensity}
\delta\Area=\int d^{d-1}\sigma\,\sqrt\gamma\;\Phi\,,\qquad \Phi\equiv\frac12\,\gamma^{ab}\,\partial_aX^M\partial_bX^N\,h_{MN}\,,
\end{equation}
where $\sigma^a$ are coordinates on the surface, $X^M(\sigma)$ is its embedding and $\gamma_{ab}$ its induced metric. We refer to $\Phi$ as the area density. The points of the surface are mutually spacelike, so that the area densities at different points commute, and
\begin{equation}\label{eq:CapacityVarianceRT}
C=\frac{1}{(4G_N)^2}\int d^{d-1}\sigma\sqrt\gamma\int d^{d-1}\sigma'\sqrt{\gamma'}\;\frac12\braket{\{\Phi(\sigma),\Phi(\sigma')\}}\,,
\end{equation}
which is the double integral of the symmetrized two-point function of the area density in the bulk state. For the thermofield double the bulk state is the Hartle--Hawking state of the two-sided black brane. In the rest of this paper we evaluate \cref{eq:CapacityVarianceRT} for the late-time surface.

\subsection{The late-time extremal surface}
\label{sec:Surface}

In ingoing Eddington--Finkelstein coordinates the black brane is
\begin{equation}\label{eq:Metric}
ds^2=-r^2f\,dv^2+2\,dv\,dr+r^2\big(dx^2+d\vec y^{\,2}\big)\,,\qquad f=1-\frac{\rH^d}{r^d}\,,\qquad T=\frac{d\,\rH}{4\pi}\,,
\end{equation}
where $\vec y$ denotes the $d-2$ directions along $\partial A$. From now on we set $\rH=1$, so that $\beta=4\pi/d$, and in numerical evaluations we use units $16\pi G_N=1$. In these units the entropy density is $s=4\pi$, the energy density is $\varepsilon=d-1$ and the pressure is $P=\varepsilon/(d-1)=1$.

\begin{figure}[t]
\centering
\includegraphics{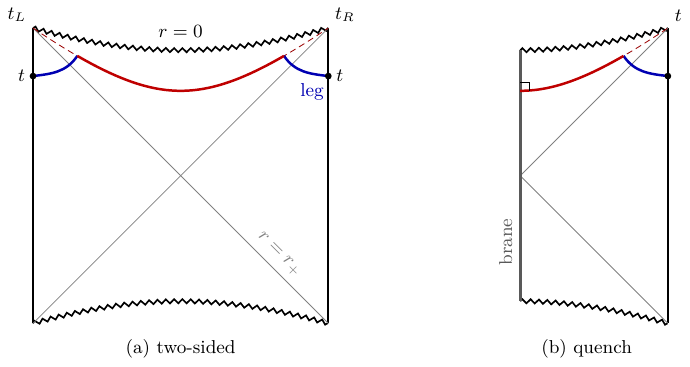}
\caption{Schematic Penrose diagrams of the extremal surface at late times. (a) The thermofield double with equal boundary times $t$. The legs (blue) leave the boundaries, cross the future horizon and join the critical portion (red), which lies on the surface $r=\rc$ (dashed) and whose length in $v$ grows linearly in $t$. (b) The global quench modeled by a tensionless end-of-the-world brane, which lies on the reflection-symmetric slice of (a). The surface ends orthogonally on the brane and is half of the surface in (a). For $d>2$ the singularity of the black brane bows in \cite{Fidkowski:2003nf}.}
\label{fig:Penrose}
\end{figure}

The extremal surface anchored on $\partial A$ at late times was found in \cite{Hartman:2013qma} and is shown in \cref{fig:Penrose}. It consists of two legs and a critical portion. The legs leave the boundaries and cross the future horizon, and their shape does not depend on $t$. The critical portion lies at a fixed radius $\rc$ inside the horizon. It is the surface $x=0$, $r=\rc$, spanned by $\vec y$ and by $v$, which is a spacelike direction inside the horizon. The area density of a surface $x=0$, $r=\text{const}$, per unit $v$ and unit volume in $\vec y$, is $\sqrt\gamma=r^{d-1}\sqrt{-f(r)}$. Inside the horizon it has a maximum, at which the surface is extremal \cite{Hartman:2013qma,Liu:2013iza},
\begin{equation}\label{eq:CriticalSurface}
\rc^d=\frac{d-2}{2(d-1)}\,,\qquad \sqrt{\gamma_c}=\rc^{d-1}\sqrt{-f(\rc)}=\frac{\sqrt d\,(d-2)^{\frac{d-2}{2d}}}{\big[2(d-1)\big]^{\frac{d-1}d}}=v_E\,.
\end{equation}

The length in $v$ of the critical portion, which we call $L$, grows as $2t$. The entropy is then $S=\sqrt{\gamma_c}\,L\,V_y/4G_N$ up to a constant, where $V_y$ is the volume in $\vec y$, and since $s=1/4G_N$ in units $\rH=1$ it grows at the rate $v_E\,s$ per unit area. This identifies $\sqrt{\gamma_c}$ with the entanglement velocity \cite{Hartman:2013qma,Liu:2013iza}. For the global quench the surface is one half of the two-sided one and ends orthogonally on the brane.

\subsection{The growth rate of the capacity}
\label{sec:GrowthRate}

Both $S$ and $C$ grow because the critical portion increases, while the legs contribute constants (\cref{app:Legs}) and only enforce the boundary condition, that the surface is anchored on $\partial A$. On the critical portion $\sqrt\gamma=\sqrt{\gamma_c}$ is constant and, by \cref{eq:AreaDensity},
\begin{equation}\label{eq:PhiCritical}
\Phi_c=\frac12\Big(\frac{h_{vv}}{g_{vv}}+\sum_{i=1}^{d-2}\frac{h_{y_iy_i}}{g_{y_iy_i}}\Big)\Big|_{x=0,\,r=\rc}\,.
\end{equation}
The background is invariant under translations in $v$, $x$ and $\vec y$, and we write the symmetrized two-point function at $r=r'=\rc$ as
\begin{equation}\label{eq:NDef}
\frac12\braket{\{\Phi_c(v,x,\vec y),\Phi_c(v',x',\vec y')\}}=\int\frac{d\omega}{2\pi}\frac{dk}{2\pi}\frac{d^{d-2}k_y}{(2\pi)^{d-2}}\;e^{-i\omega(v-v')+ik(x-x')+i\vec k_y\cdot(\vec y-\vec y')}\;N(\omega,k,\vec k_y)\,.
\end{equation}
In \cref{eq:CapacityVarianceRT} the integrals over $\vec y$ and $\vec y'$ select $\vec k_y=0$ and give a factor $V_y$, the surface sits at $x=x'=0$, and the integrals over $v$ and $v'$ along a portion of length $L$ give
\begin{equation}\label{eq:CapacityL}
C=\frac{\gamma_c\,V_y}{(4G_N)^2}\int\frac{d\omega}{2\pi}\,\frac{4\sin^2(\omega L/2)}{\omega^2}\int\frac{dk}{2\pi}\,N(\omega,k,0)\,.
\end{equation}
For large $L$ the weight $4\sin^2(\omega L/2)/\omega^2$ has area $2\pi L$ and is concentrated at $|\omega|\lesssim1/L$. The coefficient of $L$ is therefore fixed by the limit $\omega\to0$ of the integral over $k$, and comparing with $S=\sqrt{\gamma_c}LV_y/4G_N$ we obtain
\begin{equation}\label{eq:RFromW}
R=4\pi\,v_E\lim_{\omega\to0}\int\frac{dk}{2\pi}\,N(\omega,k,0)\,,
\end{equation}
in units $16\pi G_N=1$.

It is important to notice that the limit $\omega\to0$ cannot be taken inside the integral over $k$. At small $\omega$ and $k$ the area density responds to the hydrodynamic sound modes of the plasma. Their poles at $\omega=\pm c_sk$ are met at $k=\pm\omega/c_s$, which tends to zero with $\omega$, and their weight survives the limit. We therefore write
\begin{equation}\label{eq:RSplit}
\begin{aligned}
R&=R_0+\Delta R\,,\qquad R_0=4\pi v_E\int\frac{dk}{2\pi}\,N(0,k,0)\,,\\
\Delta R&=4\pi v_E\lim_{\omega\to0}\int\frac{dk}{2\pi}\big[N(\omega,k,0)-N(0,k,0)\big]\,.
\end{aligned}
\end{equation}
We refer to $R_0$ as the zero-frequency part and to $\Delta R$ as the sound term. At $\omega=0$ the two-point function $N(0,k,0)$ does not depend on the gauge of the metric perturbations (\cref{sec:Slab}), while at $\omega\neq0$ it does. In \cref{sec:SoundTerm} we fix the gauge in which the advanced time is the boundary time, which is the one appropriate for a surface anchored at fixed boundary times.

The two parts differ in their physics as well as in the tools they require. The zero-frequency part comes from the fluctuations of the metric at wavelengths of order $\beta$, where the plasma has no description simpler than the full gravitational one. It requires the two-point function of the metric perturbations at zero frequency inside the horizon, and it depends on the dynamics of these perturbations at the thermal scale. The sound term comes from wavelengths much larger than $\beta$, where the fluctuations of the plasma are described by hydrodynamics, the universal effective theory at long wavelengths. It requires only the hydrodynamic limit of the two-point function, and we shall find that it has a closed form, fixed by the speed of sound and by the thermal energy fluctuations. In \cref{sec:KI,sec:Interior} we develop the tools for both parts, and in \cref{sec:Results} we evaluate them.

\section{The sound channel in ingoing coordinates}
\label{sec:KI}

In this section we describe the metric perturbations which contribute to \cref{eq:RFromW}, and we express the area density of the surface in terms of a single gauge-invariant field.

\subsection{The master field}
\label{sec:Master}

Only perturbations with $\vec k_y=0$ enter \cref{eq:RFromW}, with dependence $e^{-i\omega v+ikx}$ on the boundary directions. With respect to the rotations of $\vec y$ they decompose into tensor, vector and scalar perturbations. The area density \eqref{eq:PhiCritical} involves only $h_{vv}$ and the trace $\sum_ih_{y_iy_i}$, which belong to the scalar perturbations. Therefore, only this channel, which contains the sound mode of the plasma, contributes.

The scalar perturbations are described by a single gauge-invariant master field \cite{Kodama:2003jz}. We use it in the form of \cite{He:2022jnc}, whose conventions we follow, and we denote it by $\MZ$. Acting on $e^{-i\omega v}$, let
\begin{equation}\label{eq:DPlusDef}
\DPlus\equiv r^2f\,\partial_r-i\omega\,,\qquad \Lk\equiv k^2+\frac{d-1}2\,r^3f'=k^2+\frac{d(d-1)}2\,r^{2-d}\,.
\end{equation}
The derivative $\DPlus$ is even under the time reversal of the black brane, which in ingoing coordinates acts as $dv\to\frac{2\,dr}{r^2f}-dv$ \cite{He:2022jnc}. The master field obeys
\begin{equation}\label{eq:KIEquation}
r^{d-3}\Lk^2\,\DPlus\Big(\frac{\DPlus\MZ}{r^{d-3}\Lk^2}\Big)+\Big(\omega^2-k^2f\Big[1-\frac{d(d-2)}{r^{d-2}\Lk}\Big]\Big)\MZ=0\,.
\end{equation}
The metric perturbation is reconstructed from $\MZ$ in the Debye gauge of \cite{He:2022jnc}. With
\begin{equation}\label{eq:XiPhiW}
\Theta=\frac r{\Lk}\Big(\DPlus-\frac12r^2f'\Big)\MZ\,,\qquad \PhW=\frac1{\Lk}\Big(r\DPlus+\frac{k^2}{d-1}\Big)\MZ\,,
\end{equation}
the perturbation is
\begin{equation}\label{eq:Debye}
h_{MN}dx^Mdx^N=\frac{\PhW}{r^{d-2}}\,ds^2+r^{3-d}\,\DPlus\Theta\,dv^2-2r^{3-d}\,\partial_r\Theta\,dv\,dr+\Big(\frac{2r^{1-d}\partial_r\Theta}f-\frac{(d-1)\PhW}{r^df}\Big)dr^2\,,
\end{equation}
where $ds^2$ is the background line element \eqref{eq:Metric}. \Cref{eq:Debye} solves the linearized Einstein equations when $\MZ$ obeys \cref{eq:KIEquation}. In this gauge $h_{vx}=0$ and $h_{xx}=h_{y_iy_i}$.

\paragraph{The horizon.} Near the horizon the characteristic exponents of \cref{eq:KIEquation} are
\begin{equation}\label{eq:HorizonExponents}
\MZ\sim(r-1)^\varsigma\,,\qquad \varsigma\in\Big\{0\,,\;\frac{2i\omega}{4\pi T}\Big\}\,,
\end{equation}
for every $d$. We denote by $\Zin$ the solution with exponent $0$, normalized by $\Zin(1)=1$. It is analytic at $r=1$, so that $e^{-i\omega v}\Zin$ is regular on the future horizon and describes waves falling into the black brane. The second solution follows from time reversal. Let $r_*=\int dr/(r^2f)$ be the tortoise coordinate, with $r_*\to0$ at the boundary. For real $\omega$ and $k$, if $\MZ$ solves \cref{eq:KIEquation} then so does $e^{2i\omega r_*}\MZ^*$, and we define
\begin{equation}\label{eq:ZoutDef}
\Zout\equiv e^{2i\omega r_*}\,\Zin^*\,.
\end{equation}
The mode $e^{-i\omega v}\Zout$ is regular on the past horizon and describes waves coming out of it.

\paragraph{The boundary.} The physical boundary condition is that the boundary metric is not deformed. The source of $\MZ$ is the Weyl factor of the induced metric at the boundary \cite{He:2022jnc},
\begin{equation}\label{eq:JZ}
J_\MZ\propto\lim_{r\to\infty}\frac{\PhW}{r^{d-2}}\,,
\end{equation}
and the state is described by the source-free solution, $J_\MZ=0$. In terms of the two branches of \cref{eq:KIEquation} at large $r$, this is a mixed condition in $d=3$, where both branches decay, and for $d\geq4$ it removes the logarithmic or growing branch, as for a field quantized with Neumann conditions \cite{He:2022jnc}.

The source-free solution, which we denote by $\ZN$, behaves as $\ZN=1-i\omega/r+\dots$ at large $r$. The condition $J_\MZ=0$ is invariant under time reversal, and we normalize $\ZN$ so that $e^{2i\omega r_*}\ZN^*=\ZN$. Outside the horizon we then have
\begin{equation}\label{eq:ZNDecomposition}
\ZN=c\,\Zin+c^*\,\Zout\,,
\end{equation}
with a complex coefficient $c(\omega,k)$. The quasinormal modes are then the zeros of the Wronskian of $\Zin$ and $\ZN$. As a check of the boundary condition, at small $k$ they reproduce the sound pole of the plasma, $\omega=c_sk-\frac i2\ns k^2$ \cite{He:2022jnc}, where $c_s=1/\sqrt{d-1}$ is the speed of sound and $\ns=\frac{2(d-2)}{d(d-1)}$ sets its attenuation.

\paragraph{The normalization.} The normalization of the two-point function of $\MZ$ follows from the symplectic structure of Einstein gravity. Consider two perturbations of the form \eqref{eq:Debye}, built from $\MZ_1$ at $(\omega,k)$ and from $\MZ_2$ at $(-\omega,-k)$. The radial component of their symplectic current \cite{Burnett:1990tww} is
\begin{equation}\label{eq:Flux}
\sqrt{-g}\,\omega^r=\frac{N_d}{r^{d-3}\Lk^2}\Big(\MZ_1\,\DPlus\MZ_2-\MZ_2\,\DPlus\MZ_1\Big)\,,\qquad N_d=\frac{(d-2)\,k^4}{2(d-1)}\,,
\end{equation}
in units $16\pi G_N=1$, where each $\DPlus$ is taken at the frequency of the field on which it acts. The current does not depend on $r$ on shell and does not involve any gauge function. The field $\MZ$ therefore behaves as a scalar field with the radial weight $N_dr^2f/(r^{d-3}\Lk^2)$. We test this normalization independently in \cref{sec:Results}.

\subsection{Slabs and their area density}
\label{sec:Slab}
So far we have considered only the critical portion, which is the part of the extremal surface of the half-space that grows with time. The extremal surface of the half-space is unique, and the critical portion is all we need for the R\'enyi entanglement velocity. In this section we nevertheless introduce a family of extremal surfaces which contains the critical portion, for two reasons. The first is the membrane of \cref{sec:Membrane}. For a region of general shape the extremal surface is not a critical portion, and on large scales it is assembled from members of this family, which are the local building blocks of the holographic membrane \cite{Mezei:2018jco,Mezei:2019zyt}. The second is a test of the sound term. Near the speed of sound the area density of these surfaces becomes a sharp probe of the sound mode, which allows us to test the sound term of \cref{sec:SoundTerm} against the full gravitational computation.

\begin{figure}[t]
\centering
\includegraphics{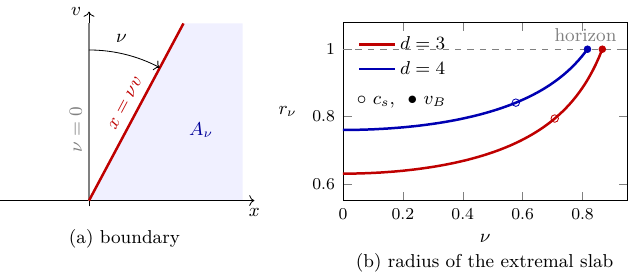}
\caption{Slabs. (a) On the boundary a slab of velocity $\nu$ is anchored on a planar interface $x=\nu v$, which bounds a region $A_\nu$. The critical portion of \cref{sec:Surface} is the case $\nu=0$. (b) The radius $\rnu$ of the extremal slab, \cref{eq:SlabRadius}, for $d=3,4$. It starts at the critical radius $\rc$ at $\nu=0$ and reaches the horizon at the butterfly velocity $v_B$ (filled dots). The open dots mark the speed of sound.}
\label{fig:Slabs}
\end{figure}

The family consists of the surfaces $x=\nu v+\text{const}$, $r=\text{const}$, spanned by $\vec y$ and by $e_1=\partial_v+\nu\,\partial_x$, and we refer to them as slabs of velocity $\nu$ (\cref{fig:Slabs}). On the boundary a slab corresponds to a planar interface which moves with velocity $\nu$. Its area density per unit $v$ and unit volume in $\vec y$ is $\sqrt\gamma=r^{d-1}\sqrt{\nu^2-f}$, which is extremal at
\begin{equation}\label{eq:SlabRadius}
\rnu^d=\frac{d-2}{2(d-1)(1-\nu^2)}\,,\qquad \sqrt{\gamma(\nu)}=\frac{v_E}{(1-\nu^2)^{\frac{d-2}{2d}}}\,.
\end{equation}
The slab reduces to the critical portion at $\nu=0$, and it reaches the horizon at the butterfly velocity $v_B=\sqrt{d/2(d-1)}$.

\paragraph{The area density in terms of the master field.} In the Debye gauge, \cref{eq:AreaDensity,eq:Debye} give for the slab
\begin{equation}\label{eq:PhiNu}
\Phi_\nu=\frac12\Big[(d-1)\frac{\PhW}{r^{d-2}}+\frac{r^{3-d}\,\DPlus\Theta}{r^2(\nu^2-f)}\Big]_{r=\rnu}\,.
\end{equation}
Integrating along the slab selects the modes on the line $\omega=\nu k$, for which the phase $e^{-i\omega v+ikx}$ is constant along the slab. On this line we eliminate the second derivative of $\MZ$ contained in $\DPlus\Theta$ with \cref{eq:KIEquation}, and the area density becomes a local function of the master field,
\begin{equation}\label{eq:PhiAlphaBeta}
\Phi_\nu=\bigg[\frac{r^{3-2d}}{4\Lk^2\,(f-\nu^2)}\Big(d(d-2)\,k^2\,r f\,\MZ+Q_\nu\,\DPlus\MZ\Big)\bigg]_{r=\rnu}\,,
\end{equation}
where $\DPlus$ is taken at $\omega=\nu k$ and
\begin{equation}\label{eq:QNu}
Q_\nu(r)=\Lk(r)\Big[2r^d\big(1-(d-1)\nu^2\big)+d-2\Big]+d(d-1)(d-2)\,r^2f\,.
\end{equation}
We denote by $\mathfrak a$ and $\mathfrak b$ the coefficients of $\MZ$ and of $\partial_r\MZ$ in \cref{eq:PhiAlphaBeta}. The function $\Lk$ is the one of \cref{eq:KIEquation}, and it is positive for real $k$, so that the coefficients are regular for every real momentum. For the critical portion, at $\nu=0$ and $\omega=0$, the relation $2\rc^d=(d-2)/(d-1)$ simplifies $Q_0$, and we write $\Phi_c=\mathfrak a_c\MZ+\mathfrak b_c\,\partial_r\MZ$, with
\begin{equation}\label{eq:AlphaBetaCritical}
\mathfrak a_c=\frac{d(d-2)\,k^2\,r^{4-2d}}{4\Lk^2}\,,\qquad \mathfrak b_c=\frac{d(d-2)\,r^{5-2d}}{4\Lk^2}\Big[\frac{\Lk}{d-1}+(d-1)\,r^2f\Big]\,,
\end{equation}
evaluated at $r=\rc$.

\paragraph{Gauge invariance.} Under a diffeomorphism $\xi=(\xi^v,\xi^r,\xi^x)(r)\,e^{-i\omega v+ikx}$ the area density of the slab changes by
\begin{equation}\label{eq:GaugeSlab}
\delta_\xi\Phi_\nu=(\nu k-\omega)\big(c_v\,\xi^v+c_x\,\xi^x+\tilde c_r\,\xi^r\big)+c_r(r)\,\xi^r\,,
\end{equation}
where the coefficients are functions of $r$, and $c_r$ vanishes at $r=\rnu$. On the line $\omega=\nu k$ the area density of the extremal slab is therefore gauge invariant, and so is the area density of the critical portion at zero frequency. This is a particular case of a general property of extremal surfaces: a diffeomorphism changes their area density by a divergence along the surface (\cref{app:Gauge}), which integrates to zero when the phase is constant along the surface.

\paragraph{The slab at the butterfly velocity.} At the horizon, where $f=0$, the coefficients of \cref{eq:PhiAlphaBeta} are
\begin{equation}\label{eq:HorizonAlphaBeta}
\mathfrak b(1)=0\,,\qquad \mathfrak a(1)=-\frac{i\,k\,\big(2(d-1)\nu^2-d\big)}{2\nu\,\big(d(d-1)+2k^2\big)}\,,
\end{equation}
and $\mathfrak a(1)$ vanishes at $\nu=v_B$. The slab of velocity $v_B$ lies on the horizon, and its area density vanishes for every $k$ on the line $\omega=v_Bk$. Its coupling to sound, on the lines $\omega=\pm c_sk$, does not vanish (\cref{app:BoostedBrane}). We use this property in \cref{sec:Membrane}.

\section{Two-point functions inside the horizon}
\label{sec:Interior}

By \cref{eq:PhiAlphaBeta} the area density of the critical portion is a linear function of the master field and of its radial derivative at $r=\rc$. The two-point function $N(\omega,k,0)$ of \cref{eq:RSplit} is therefore determined by the two-point function of $\MZ$ between two points at $r=\rc$, which lie inside the horizon, in the Hartle--Hawking state. In this section we obtain this function, and in particular its limit at zero frequency, which determines $R_0$.

For scalar fields on asymptotically flat black holes the Hartle--Hawking two-point function between interior points was obtained in \cite{Lanir:2017oia} as a sum over modes adapted to the interior (see also \cite{Candelas:1985ip}), starting from the Unruh state and its Bogoliubov coefficients on the past horizon. We rederive it for the master field as an analytic continuation of the bulk-to-bulk propagator of the gravitational Schwinger--Keldysh (grSK) geometry \cite{Glorioso:2018mmw,Jana:2020vyx}, in which the master field was studied in \cite{He:2022jnc}.

It is important to notice that the grSK geometry has no interior, since it consists of two copies of the exterior of the black brane joined at the horizon. We therefore first write the two-point function outside the horizon as a component of the grSK propagator (\cref{sec:Exterior}), then continue it through the future horizon (\cref{sec:Continuation}), and finally take its limit at zero frequency (\cref{sec:Static}).\footnote{The construction uses only three properties of \cref{eq:KIEquation}. It is a single linear radial equation with a conserved current, its ingoing solution is analytic at the horizon, and its characteristic exponents are those of \cref{eq:HorizonExponents}. It therefore applies to any field with these properties.}

Since the interior is not part of the grSK contour, the step from the exterior to the interior is an analytic continuation around the branch point at the horizon, and such a step must be handled with care. We therefore check it in two ways in \cref{app:Rule}. We first compare the result with the interior function of \cite{Lanir:2017oia}, which is obtained by a different route, from the Unruh state and its Bogoliubov coefficients, and we find that the two agree for general radii. This comparison does not prove that our continuation is correct, but it shows that it is consistent with an independent construction. We then test the continuation against an exact propagator, that of a scalar field in AdS$_5$-Rindler, whose Hartle--Hawking state is the vacuum of global AdS$_5$.

\subsection{The grSK propagator of the master field}
\label{sec:Exterior}

Outside the horizon the Hartle--Hawking state is thermal, and its two-point functions follow from the bulk-to-bulk propagator of the grSK geometry \cite{Loganayagam:2022zmq}. In this subsection we first review the geometry and the boundary conditions of the master field, following \cite{He:2022jnc}. We then construct the propagator, and we read off from it the two-point function which we continue in \cref{sec:Continuation}.

\begin{figure}[t]
\centering
\includegraphics{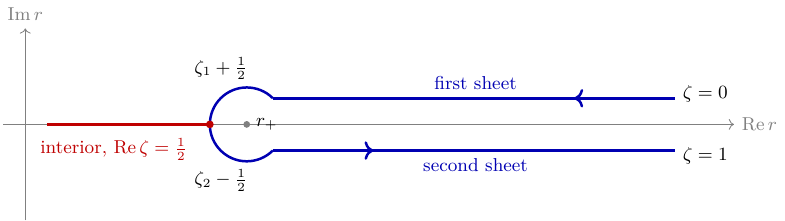}
\caption{The grSK contour in the complex $r$ plane. The first sheet, with $\zeta=0$ at the boundary, and the second sheet, with $\zeta=1$, are joined by a turn around the horizon. The interior $0<r<r_+$ is not part of the contour. It is reached from the two sheets by half-turns through the upper and the lower half plane, which shift $\zeta$ by $+\frac12$ and $-\frac12$ (\cref{sec:Continuation}).}
\label{fig:grSK}
\end{figure}

\paragraph{The grSK geometry.} The grSK geometry \cite{Glorioso:2018mmw,Jana:2020vyx} is the black brane with a complexified radial coordinate, which runs along the contour of \cref{fig:grSK}, from the boundary to the horizon, around it, and back to the boundary. Following \cite{He:2022jnc}, we parametrize this contour by the mock tortoise coordinate $\zeta$, defined by
\begin{equation}\label{eq:ZetaDef}
\frac{dr}{d\zeta}=\frac{i\beta}2\,r^2f\,,
\end{equation}
with $\zeta=0$ at the boundary of the first sheet. Near the horizon $\zeta=-\frac i{2\pi}\log(r-1)$ up to a regular function, for every $d$. Therefore, $\zeta$ increases by $1$ when $r$ goes once counterclockwise around $r=1$, and $\zeta=1$ at the boundary of the second sheet. On the first sheet $\zeta=-\frac{2i}\beta\,r_*$, with the tortoise coordinate of \cref{sec:Master}. Time reversal maps the ingoing solution $\Gin$ at $(\omega,k)$ onto the outgoing solution \cite{Jana:2020vyx,He:2022jnc}
\begin{equation}\label{eq:GoutDef}
\Gout(\zeta,\omega,k)=e^{-\beta\omega\zeta}\,\Gin(\zeta,-\omega,k)\,.
\end{equation}
For real $\omega$ and $k$ the ingoing solution at $-\omega$ is the complex conjugate of the one at $\omega$. On the first sheet $\Zin$ and $\Zout$ of \cref{sec:Master} are thus $\Gin$ and $\Gout$, normalized at the horizon instead of at the boundary. The ingoing solution is analytic at the horizon and returns to itself on the second sheet, while $\Gout$ acquires the factor $e^{-\beta\omega}$. This monodromy is the origin of the thermal factors of the grSK correlators \cite{Jana:2020vyx,He:2022jnc}.

\paragraph{The boundary conditions.} As we noticed in \cref{sec:Master}, the condition that the boundary metric is not deformed is a Neumann condition for the master field \cite{He:2022jnc}. The source $J_\MZ$ of $\MZ$ is the asymptotic value of its conjugate momentum, which is proportional to the Weyl factor \eqref{eq:JZ} of the boundary metric, while its boundary value $\PoZ\equiv\lim_{r\to\infty}\MZ$ is the expectation value of the dual operator.\footnote{For $d\geq4$ the limit requires counterterms \cite{He:2022jnc}. The spectral function below follows from the conserved current \eqref{eq:BoundaryFlux}, which does not require them.} After a Legendre transform, $\PoZ$ becomes a Dirichlet datum, and it is the modulus of the sound mode in the Wilsonian influence functional of \cite{He:2022jnc}.

In the Hartle--Hawking state no source is turned on, so that $J_\MZ=0$ on both boundaries of the contour. We normalize the source as $J_\MZ=\frac{d-2}{2(d-1)}\lim_{r\to\infty}\PhW/r^{d-2}$. With this normalization the conserved current \eqref{eq:Flux} of two solutions, at $(\omega,k)$ and at $(-\omega,-k)$, takes at the boundary the form
\begin{equation}\label{eq:BoundaryFlux}
\sqrt{-g}\,\omega^r\;\xrightarrow{\;r\to\infty\;}\;k^2\Big(\PoZ_1\,J_{\MZ,2}-J_{\MZ,1}\,\PoZ_2\Big)\,.
\end{equation}

For the ingoing solution the ratio $K_\MZ\equiv J_\MZ[\Zin]/\PoZ[\Zin]$ does not depend on the normalization of $\Zin$. It is the kernel of the influence functional, and the retarded function of the modulus is its inverse, $G^{\rm ret}_\MZ=-1/(k^2K_\MZ)$ \cite{He:2022jnc}.\footnote{In the conventions of \cite{He:2022jnc} the retarded function is $i\,G^{\rm ret}_\MZ$. The kernel $K_\MZ$ is twice the one of \cite{He:2022jnc}, where the scalar contribution to the action is written together with its complex conjugate. With the normalization used here, the static susceptibilities of the energy and momentum densities are $d(d-1)$ and $d$, in units $16\pi G_N=1$, whose ratio $d-1$ is required by thermodynamics.} At leading order in gradients \cite{He:2022jnc}
\begin{equation}\label{eq:KsDef}
K_\MZ=\frac{\KS(\omega,k)}{d(d-1)^2}\,,\qquad \KS(\omega,k)\equiv-\omega^2+\frac{k^2}{d-1}+\ns\,k^2\,\Gamma_s(\omega,k)\,,\qquad \Gamma_s(\omega,k)=-i\omega+\dots\,,
\end{equation}
where $\KS$ is the sound dispersion function, whose zeros are the sound modes. The spectral function of the modulus is then
\begin{equation}\label{eq:Spectral}
\rho_\MZ(\omega,k)\equiv-2\,\text{Im}\,G^{\rm ret}_\MZ=2\,\text{Im}\frac1{k^2K_\MZ(\omega,k)}\,.
\end{equation}

\paragraph{The bulk-to-bulk propagator.} On the grSK contour the bulk-to-bulk propagator is built from $\Gin$ and $\Gout$ alone \cite{Loganayagam:2022zmq}. In the Neumann form needed here we normalize the ingoing solution to unit source, $\Gin=\Zin/J_\MZ[\Zin]$. The combinations
\begin{equation}\label{eq:GRGL}
G_R=e^{\beta\omega}\nB\big(\Gin-\Gout\big)\,,\qquad G_L=-\nB\big(\Gin-e^{\beta\omega}\Gout\big)\,,
\end{equation}
with $\nB=1/(e^{\beta\omega}-1)$, have unit source at $\zeta=1$ and at $\zeta=0$, respectively, and no source at the other end. The propagator is
\begin{equation}\label{eq:Gbb}
\begin{aligned}
\mathbb G(\zeta,\zeta')={}&\frac{e^{\beta\omega\zeta'}}{(1+\nB)\,k^2\big[K_\MZ(\omega,k)^{-1}-K_\MZ(-\omega,k)^{-1}\big]}\\
&\times\Big[\theta(\zeta-\zeta')\,G_L(\zeta)\,G_R(\zeta')+\theta(\zeta'-\zeta)\,G_L(\zeta')\,G_R(\zeta)\Big]\,,
\end{aligned}
\end{equation}
where $\theta$ is the step function ordered along the contour. Its normalization is fixed by the conserved current, as in \cite{Loganayagam:2022zmq}, and since the current at the boundary is \cref{eq:BoundaryFlux}, the Neumann conditions replace the boundary function of \cite{Loganayagam:2022zmq} by $k^2/K_\MZ$.

We are interested in the component of \cref{eq:Gbb} in which the two points lie on different sheets. When the first point lies on the first sheet, $\zeta=\zeta(r_1)$, and the second on the second sheet, $\zeta'=\zeta(r_2)+1$, we find $\mathbb G=-i\,W(\omega;r_1,r_2)$, with
\begin{equation}\label{eq:WExterior}
W(\omega;r_1,r_2)=(1+\nB)\,\rho_\MZ(\omega,k)\,\ZN(r_1)\,\ZN(r_2)^*\,,
\end{equation}
where $\ZN$ is the source-free solution of \cref{eq:ZNDecomposition}, normalized by $\PoZ[\ZN]=1$. With the two sheets exchanged the weight $1+\nB$ is replaced by $\nB$. These two components are the two Wightman functions of $\MZ$ at fixed $(\omega,k)$, and it is $W$ that we continue in \cref{sec:Continuation}.

\paragraph{Boundary and bulk two-point functions.} \Cref{eq:WExterior} has a simple interpretation. At fixed $(\omega,k)$ the solutions with $J_\MZ=0$ form a one-dimensional space, spanned by $\ZN$. In the Hartle--Hawking state each mode of the bulk field is therefore the modulus times the source-free solution, and $W$ is the Wightman function of $\PoZ$, $(1+\nB)\rho_\MZ$, times the radial profiles $\ZN(r_1)\ZN(r_2)^*$. At the boundary, where $\ZN\to1$, $W$ reduces to the Wightman function of the modulus, which is the boundary correlator of \cite{He:2022jnc} and which determines the sound term in \cref{sec:SoundTerm}. In the bulk the same weight multiplies the radial profiles, and at $r=\rc$ it gives the two-point function of the area density.

\paragraph{The weight in terms of horizon data.} The continuation of \cref{sec:Continuation} acts differently on the ingoing and the outgoing parts of $\ZN$, since $\Zin$ is analytic at the horizon and $\Zout$ is not. We therefore need the weight $\rho_\MZ$ in terms of the decomposition \eqref{eq:ZNDecomposition}, $\ZN=c\,\Zin+c^*\Zout$, whose coefficient $c(\omega,k)$ is fixed by the condition $J_\MZ[\ZN]=0$. To this end, we evaluate the conserved current \eqref{eq:Flux} at both ends. For $\Zin$ and its complex conjugate, at the horizon, where $\DPlus\Zin\to-i\omega$, it equals $2i\omega\,\Nh$, with
\begin{equation}\label{eq:Nh}
\Nh\equiv\frac{N_d}{\Lk(1)^2}\,.
\end{equation}
At the boundary it equals $2ik^2\,\text{Im}\big(\PoZ[\Zin]J_\MZ[\Zin]^*\big)$, by \cref{eq:BoundaryFlux}.

We next evaluate the current of $\ZN$ and $\Zin^*$. The current of $\Zout$ and $\Zin^*$ vanishes, since $e^{-i\omega r_*}\Zout=e^{i\omega r_*}\Zin^*$, and the current of $\ZN$ and $\Zin^*$ is therefore $2i\omega\Nh\,c$. At the boundary the latter equals $k^2J_\MZ[\Zin]^*$, since $\ZN$ has no source and unit boundary value. Combining the two evaluations with \cref{eq:Spectral}, we obtain
\begin{equation}\label{eq:SpectralHorizon}
\rho_\MZ(\omega,k)=\frac{2\,\text{Im}\big(\PoZ[\Zin]J_\MZ[\Zin]^*\big)}{k^2\,|J_\MZ[\Zin]|^2}=\frac1{2\omega\,\Nh\,|c|^2}\,.
\end{equation}
The spectral weight is thus the inverse of the flux into the horizon of the ingoing part of the source-free solution.

\subsection{Continuation through the future horizon}
\label{sec:Continuation}

The Hartle--Hawking state is characterized by the analyticity of its correlators across the future horizon. On the grSK contour this is the analyticity of the solutions around the branch point at the horizon \cite{Jana:2020vyx,He:2022jnc}, and \cite{Sivakumar:2024iqs} shows that the continuation through the lower half of the complex radial plane maps one exterior of the two-sided black brane onto the other, with a factor $e^{-\beta\omega/2}$. In Kruskal coordinates the same analyticity underlies the real-time prescription of \cite{Herzog:2002pc}. We now use it to continue \cref{eq:WExterior} into the interior.

Inserting the decomposition \eqref{eq:ZNDecomposition} into \cref{eq:WExterior}, we obtain four terms, which we continue one factor at a time. The factors $\Zin(r_1)$ and $\Zin(r_2)^*$ are analytic at the horizon and continue into the interior as they stand. The outgoing factor $\Zout(r_1)$, on the other hand, is proportional to $e^{-\beta\omega\zeta_1}$, and $\Zout(r_2)^*$ is proportional to $e^{\beta\omega\zeta_2}$.

The first point lies on the first sheet, and we continue it into the interior through the upper half of the $r$ plane, in the direction of the contour, so that $\zeta_1\to\zeta_1+\frac12$. The second point lies on the second sheet, and we continue it through the lower half, so that $\zeta_2\to\zeta_2-\frac12$ (\cref{fig:grSK}). Both points then lie in the interior, at $\text{Re}\,\zeta=\frac12$, halfway along the turn around the horizon that produces the factor $e^{-\beta\omega}$ of \cref{sec:Exterior}, and each of the two outgoing factors acquires the factor $e^{-\beta\omega/2}$. In Kruskal coordinates $U=-e^{-2\pi T(v-2r_*)}$ is proportional to $-(r-1)$ at fixed $v$, so that these are the lower half of the $U_1$ plane and the upper half of the $U_2$ plane, as in the prescription of \cite{Herzog:2002pc}.

Using \cref{eq:SpectralHorizon}, the two-point function for two points inside the future horizon is
\begin{equation}\label{eq:InteriorRule}
\begin{aligned}
W(\omega;r_1,r_2)={}&\frac1{2\omega\Nh}\Big[(1+\nB)\,\Zin(r_1)\Zin(r_2)^*+\nB\,\Zout(r_1)\Zout(r_2)^*\Big]\\
&+\frac{(c/c^*)\,\Zin(r_1)\Zout(r_2)^*+(c^*/c)\,\Zout(r_1)\Zin(r_2)^*}{2\omega\Nh\;2\sinh(\beta\omega/2)}\,,
\end{aligned}
\end{equation}
where inside the horizon $\Zout=e^{2i\omega r_*}\Zin^*$, with $r_*$ defined with $\log|r-1|$. The first line is the thermal occupation of the infalling and outgoing modes. The second line is the correlation between them which the thermofield double creates, with the weight $\sqrt{\nB(1+\nB)}$ familiar from \cite{Herzog:2002pc}. The only datum of the boundary which survives in \cref{eq:InteriorRule} is the phase of $c$. In \cref{app:Rule} we show that \cref{eq:InteriorRule} agrees with the interior function of \cite{Lanir:2017oia}, and we test it against an exact propagator.

\subsection{The static limit}
\label{sec:Static}

Only the limit $\omega\to0$ of \cref{eq:InteriorRule} at equal radii is needed for $R_0$. At $\omega=0$, \cref{eq:KIEquation} has two static solutions. The first is $g_0\equiv\Zin|_{\omega=0}$, which is regular at the horizon, with $g_0(1)=1$. The second, $g_1$, carries the logarithm of the horizon, and we fix it by the expansion of the ingoing solution at small $\omega$,
\begin{equation}\label{eq:g1Def}
e^{-i\omega r_*}\,\Zin=g_0-i\omega\,g_1+O(\omega^2)\,,\qquad g_1=\frac1{4\pi T}\Big[\log|r-1|\,g_0+\text{regular}\Big]\,.
\end{equation}
Let $\psi_s=\lambda_0\,g_0+\lambda_1\,g_1$ be the source-free static solution. Expanding \cref{eq:InteriorRule} at small $\omega$, the terms which are singular in $\omega$ cancel, and we find
\begin{equation}\label{eq:StaticNoise}
\lim_{\omega\to0}W(\omega;r,r)=\frac1{\Nh}\Big[\frac{2T}{\lambda_1^2}\,\psi_s(r)^2+\frac\beta8\,g_0(r)^2\Big]\,.
\end{equation}
The first term is the exterior function \eqref{eq:WExterior} continued through the horizon. The second term comes from the half-turn of \cref{sec:Continuation}: near the horizon the shift $\zeta\to\zeta\pm\frac12$ is the continuation $\log(r-1)\to\log|r-1|\pm i\pi$ of the logarithm in $g_1$, which adds $\frac\beta8g_0^2$ to its modulus squared.

The area density of the critical portion is $\Phi_c=\mathfrak a_c\MZ+\mathfrak b_c\,\partial_r\MZ$ at $r=\rc$, with the coefficients of \cref{eq:AlphaBetaCritical}. Each term of \cref{eq:StaticNoise} is a product of two real solutions at the same radius, and replacing each solution by its area density we obtain the two-point function of the area density of the critical portion,
\begin{equation}\label{eq:NStatic}
N(0,k,0)=\frac1{\Nh}\Big[\frac{2T}{\lambda_1^2}\,\Phi_c[\psi_s]^2+\frac\beta8\,\Phi_c[g_0]^2\Big]\,,\qquad \Phi_c[\psi]\equiv\mathfrak a_c\,\psi(\rc)+\mathfrak b_c\,\psi'(\rc)\,.
\end{equation}
This is the integrand of the zero-frequency part. 

\section{The R\'enyi entanglement velocity of the thermofield double}
\label{sec:Results}

We now evaluate the two parts of the growth rate of the capacity, \cref{eq:RSplit}, for the thermofield double.

\subsection{The zero-frequency part}
\label{sec:R0}

By \cref{eq:RSplit}, the zero-frequency part is
\begin{equation}\label{eq:R0}
R_0=4\,v_E\int_0^\infty dk\,N(0,k,0)\,,
\end{equation}
in units $16\pi G_N=1$, with $N(0,k,0)$ given by \cref{eq:NStatic}. For each momentum $k$ the integrand requires the two static solutions $g_0$ and $g_1$ of \cref{eq:KIEquation}, the coefficients $\lambda_0$ and $\lambda_1$ of their source-free combination $\psi_s$, and the area densities of $\psi_s$ and $g_0$ at $\rc$, given by \cref{eq:AlphaBetaCritical}. We construct $g_0$ and $g_1$ from Frobenius series at the horizon and continue them by numerical integration of the radial equation, inward to $\rc$ and outward to large $r$, where the condition $J_\MZ=0$ fixes $\lambda_0/\lambda_1$. The integral over $k$ is then computed by quadrature (\cref{app:Numerics}). The integrand is finite as $k\to0$ and decays as $k^{-3}$, and the results are given in \cref{tab:R}.

Recall that the integrand \eqref{eq:NStatic} has two terms of different origin. The first is the exterior two-point function \eqref{eq:WExterior} continued through the horizon, while the second comes from the half-turn of \cref{sec:Continuation}, and it is therefore a consequence of the continuation \eqref{eq:InteriorRule} inside the horizon. Since this continuation around the branch point at the horizon is the least standard step of our construction, we would like to know how much of $R_0$ depends on it. We find that the second term gives $67\%$ of $R_0$ for $d=3$ and $44\%$ for $d=4$, and that its share decreases with $d$, to $11\%$ for $d=10$. The value of $R_0$ therefore rests on this continuation, and for this reason we compare it with the interior function of \cite{Lanir:2017oia} and test it against an exact propagator in \cref{app:Rule}.

The zero-frequency part has no closed form that we know of, and this is what one should expect. Its integrand is not concentrated at small $k$, and $R_0$ receives its weight from wavelengths of order $\beta$. At these wavelengths the static metric perturbations inside the horizon have no description simpler than the linearized Einstein equations, and $R_0$ depends on their full dynamics. It is therefore a non-universal quantity, which depends on the theory and, through the velocity of the slab in \cref{sec:Membrane}, on the configuration, but not on the state among those which thermalize locally (\cref{sec:States}). The sound term, in contrast, comes from long wavelengths, where hydrodynamics is the universal effective description of the plasma, and it is natural that it is fixed in closed form by thermodynamic data.

\subsection{The sound term}
\label{sec:SoundTerm}

The sound term has a simple physical origin, which we first describe in words. The area density of the critical portion responds to the local energy density of the plasma. At long wavelengths the fluctuations of the energy density do not relax locally, since energy is conserved, and they propagate instead as sound waves, which cross the surface $x=0$ and keep its area correlated along $v$ for a time of order $1/(c_sk)$. Their contribution to the growth of the variance survives the limit of long wavelengths, and it sits at the frequencies $\omega=\pm c_sk$ at which the waves cross the surface. At strictly zero frequency it is absent, which is why the limit $\omega\to0$ cannot be taken inside the integral over $k$.

In the two-point function $N$ the sound waves appear at small $\omega$ and $k$ as the sound pole of the retarded function of the modulus $\PoZ$. The sound term therefore requires two ingredients, the two-point function of the modulus near the sound pole and the area density of a slab per unit modulus, and we determine both with the gradient expansion of the master field \cite{He:2022jnc}.

\paragraph{The correlator of the modulus.} By \cref{eq:WExterior} with $\ZN\to1$, the symmetrized two-point function of the modulus is $(\nB+\frac12)\rho_\MZ$. For $\omega\ll T$ we have $\nB+\frac12\simeq T/\omega$, and with \cref{eq:Spectral,eq:KsDef} at leading order in gradients we obtain
\begin{equation}\label{eq:GSym}
G^\MZ_{\rm sym}(\omega,k)\simeq\frac{2\,T\,d\,(d-1)^2\,\ns}{(\omega^2-c_s^2k^2)^2+\ns^2\,\omega^2k^4}\,.
\end{equation}
At $\omega=0$ this function is part of the zero-frequency part $R_0$. At small $\omega\neq0$ it has, in addition, two narrow peaks at $k=\pm\omega/c_s$, where $G^\MZ_{\rm sym}\to\frac{2\pi T\,d\,(d-1)^2}{|\omega|\,k^2}\,\delta(\omega^2-c_s^2k^2)$, and whose weight does not depend on the attenuation.

\paragraph{The area density per unit modulus.} For $\omega\ll T$ the interior function \eqref{eq:InteriorRule} is the exterior one continued through the horizon. The two-point function of the area density of a slab is then $G^\MZ_{\rm sym}$ times the square of the area density of the source-free solution $\ZN$, which has unit modulus. On the sound cone, $\omega=\vph k$ with $\vph=\pm c_s$, the source-free solution is proportional to $\Zin+\Zout$. With the gradient expansion of \cite{He:2022jnc} through second order we find at the slab radius
\begin{equation}\label{eq:LambdaDebye}
\Phi_\nu[\ZN]=\frac{d-2}{d^2}\,\frac{k^2}{d-1}\,,
\end{equation}
for every velocity $\nu$ and every $d$.

This is not yet the response of the area at fixed boundary time. In the Debye gauge $h_{rr}\neq0$, so that the lines of constant $v$ and $x$ are not null, and $v$ is not the advanced time. We therefore go to the gauge in which $g_{rr}=0$ and $g_{yy}=r^2$, so that $v$ labels the ingoing null rays, and in which $v$ is the boundary time at the boundary. It is reached by the diffeomorphism with $\xi^r=-h_{yy}/2r$ and $\partial_r\xi^v=-\frac12h_{rr}$, with $\xi^v\to0$ at the boundary.\footnote{At the order of the gradient expansion used here this gauge also has $g_{rv}=1$, as the metric of the fluid/gravity correspondence \cite{Bhattacharyya:2008mz}. For the exact modes the three conditions $g_{rr}=0$, $g_{rv}=1$ and $g_{yy}=r^2$ cannot be imposed together, and $g_{rv}$ is left free.} Its component $\xi^v$ is of order $k\PoZ$, i.e., of order $1/k$ relative to \cref{eq:LambdaDebye}. It is therefore not small at long wavelengths. By \cref{eq:GaugeSlab} it changes the area density by a term proportional to $\nu k-\omega$, which is a total derivative along the slab and accounts for the fluctuation of the coordinate length of the slab at fixed advanced time. Adding this term to \cref{eq:LambdaDebye} we find
\begin{equation}\label{eq:LambdaCoupling}
\Phi_\nu=\cpl(\nu,\vph)\,\frac{k^2}{d-1}\,\PoZ\,,\qquad \cpl(\nu,\vph)=\frac{d-2(d-1)\,\nu\,\vph}{d^2}\,.
\end{equation}
The difference between \cref{eq:LambdaCoupling,eq:LambdaDebye} is $(\nu k-\omega)$ times $-2\vph\,k\PoZ/d^2$, and it vanishes on the line $\omega=\nu k$, where the area density is gauge invariant. Since the surface is anchored at fixed boundary times, and the advanced time is the boundary time at the boundary, the growth of the capacity per unit boundary time is governed by \cref{eq:LambdaCoupling}. On the critical portion $\cpl=1/d$.

\paragraph{The result.} By \cref{eq:RSplit}, the sound term is the weight of the two peaks of \cref{eq:GSym}, multiplied by the square of the area density \eqref{eq:LambdaCoupling}. The integral runs over the hydrodynamic range $|k|<\Lambda\ll T$, since outside this range $N(\omega,k,0)-N(0,k,0)$ vanishes as $\omega\to0$. Inside it only the peaks contribute, so that
\begin{equation}\label{eq:DeltaR}
\begin{aligned}
\Delta R&=4\pi v_E\,\cpl^2\lim_{\omega\to0}\int_{-\Lambda}^{\Lambda}\frac{dk}{2\pi}\Big(\frac{k^2}{d-1}\Big)^2\Big[G^\MZ_{\rm sym}(\omega,k)-G^\MZ_{\rm sym}(0,k)\Big]\\
&=4\pi v_E\,\cpl^2\,T\,d\,(d-1)^{3/2}=v_E\,(d-1)^{3/2}\,,
\end{aligned}
\end{equation}
for every $d$, independently of $\Lambda$. The sound term is fixed by the speed of sound, by the residue of the sound pole and by the coupling \eqref{eq:LambdaCoupling}, and it does not depend on the attenuation $\ns$.

We can validate the ingredients of \cref{eq:DeltaR} with the full gravitational computation. On the line $\omega=\nu k$ the area density of a slab is gauge invariant (\cref{sec:Slab}), and its two-point function follows from \cref{eq:InteriorRule} with the modes of \cref{eq:KIEquation} at nonzero frequency. As $\nu\to c_s$ this line approaches the sound pole, and at small $k$ the two-point function becomes the sound peak of \cref{eq:GSym}, of height $2T\,d\,\ns\,\cpl(\nu,\nu)^2/(\nu^2-c_s^2)^2$, with no free parameter. We compute this height from the full gravitational two-point function, i.e., from \cref{eq:InteriorRule} with the numerical modes of \cref{eq:KIEquation} on the line $\omega=\nu k$, at $\nu=c_s(1\pm0.003)$ and extrapolated to $k\to0$ (\cref{app:Numerics}). The computed and predicted heights agree to $1.7\times10^{-5}$ in $d=3$, and better in higher dimensions, up to $d=10$. This comparison tests at once the normalization \eqref{eq:Flux}, the classical limit of \cref{eq:InteriorRule} for the gravitational field, and the coupling \eqref{eq:LambdaCoupling}.

A comparison at $\omega=0$ would not test the coupling, since there $(\frac{k^2}{d-1})^2G^\MZ_{\rm sym}$ is proportional to $\ns$, i.e., of first order in gradients, and first-order corrections to $\cpl$ enter at the same order. For $d=3$ we have also evaluated the sound term itself without the gradient expansion, from \cref{eq:InteriorRule} at small nonzero $\omega$ in the gauge of the ingoing null rays, and it agrees with \cref{eq:DeltaR} to $2\times10^{-4}$ after extrapolation to $\omega\to0$ (\cref{app:Numerics}).

\paragraph{Comparison with hydrodynamics.} The sound term has a simple interpretation in terms of the hydrodynamics of the plasma. For a source-free solution the modulus determines the energy density \cite{He:2022jnc},
\begin{equation}\label{eq:Dictionary}
\delta\varepsilon=\frac{k^2}{d-1}\,\PoZ\,,
\end{equation}
in units $16\pi G_N=1$, so that the factor $k^2/(d-1)$ in \cref{eq:LambdaCoupling,eq:DeltaR} converts the modulus into the energy density. With $\varepsilon+P=Ts=d$ in these units, $(\frac{k^2}{d-1})^2G^\MZ_{\rm sym}$ is the symmetrized correlator of the energy density of linearized hydrodynamics \cite{Kovtun:2012rj}, the integral in \cref{eq:DeltaR} is
\begin{equation}\label{eq:Jee}
\lim_{\omega\to0}\int_{-\Lambda}^{\Lambda}\frac{dk}{2\pi}\Big[G_{\varepsilon\varepsilon}(\omega,k)-G_{\varepsilon\varepsilon}(0,k)\Big]=\frac{T(\varepsilon+P)}{c_s^3}\,,
\end{equation}
and $\cpl$ is the area density per unit energy density.

In these variables the sound term takes the form $\Delta R=4\pi v_E\,\cpl^2\,T(\varepsilon+P)/c_s^3=v_E/c_s^3$. Two powers of $1/c_s$ come from the size of the thermal energy fluctuations, $T^2c_V=T(\varepsilon+P)/c_s^2$, and the third from the time which a sound wave spends on the surface. On the critical portion the coupling $\cpl=1/d$ equals $d\ln s/d\varepsilon$, so that the area density follows the local entropy density.

The gauge of the ingoing null rays is the gauge of the fluid/gravity correspondence \cite{Bhattacharyya:2008mz}, in which the bulk is locally a boosted black brane whose temperature and velocity follow the hydrodynamic fields of the plasma. In this language \cref{eq:LambdaCoupling} has a direct derivation, which we give in \cref{app:BoostedBrane}. A sound wave with phase velocity $\vph$ perturbs the temperature of the brane through $\delta\varepsilon$ and its velocity by $\delta u_x=\vph\,\delta\varepsilon/(\varepsilon+P)$, and inserting the linearized boosted brane in \cref{eq:AreaDensity} gives $\cpl(\nu,\vph)$ for any phase velocity.

\subsection{The R\'enyi entanglement velocity}
\label{sec:Slope}

The total growth rate $R=R_0+\Delta R$ and the slope $a=(d-1-R)/2$ are given in \cref{tab:R}.
\begin{table}[t]
\centering
\begin{tabular}{cccc}
\hline
$d$ & $R_0$ & $R$ & $a$\\
\hline
3 & 1.1024852 & 3.0466465 & $-0.5233232$\\
4 & 2.3883504 & 5.6120602 & $-1.3060301$\\
5 & 3.8906186 & 8.6029885 & $-2.3014943$\\
6 & 5.5784421 & 11.959372 & $-3.4796859$\\
7 & 7.4309780 & 15.641968 & $-4.8209842$\\
8 & 9.4333033 & 19.622425 & $-6.3112124$\\
9 & 11.574081 & 23.878939 & $-7.9394696$\\
10 & 13.844313 & 28.394028 & $-9.6970141$\\
\hline
\end{tabular}
\caption{The growth rate of the capacity in units of that of the entropy, $R=R_0+\Delta R$, for the thermofield double, with its zero-frequency part $R_0$ and the sound term $\Delta R=v_E(d-1)^{3/2}$, and the slope $a=(d-1-R)/2$ of the R\'enyi entanglement velocity at $n=1$.}
\label{tab:R}
\end{table}
In every dimension $R>d-1$, so that the R\'enyi entanglement velocity decreases with $n$,
\begin{equation}\label{eq:vnResult}
\frac{v_E^{(n)}}{v_E}\approx1-0.523\,(n-1)\quad(d=3)\,,\qquad \frac{v_E^{(n)}}{v_E}\approx1-1.306\,(n-1)\quad(d=4)\,,
\end{equation}
up to terms of order $(n-1)^2$.

The sign of the slope holds for every $d\geq3$, for the following reason. The zero-frequency part is positive, since it is the integral of a two-point function at coincident radii. The sound term satisfies $\Delta R/(d-1)=v_E/c_s$, the entanglement velocity in units of the speed of sound, which is larger than one at $d=4$ and increases with $d$. Hence, $\Delta R>d-1$, and $a<0$, for every $d\geq4$ independently of the value of $R_0$.

In $d\geq4$ the sign of the slope is thus decided by a comparison between two velocities, and the same ratio $v_E/c_s$ will decide in \cref{sec:Strip} whether sound crosses a strip before its entropy saturates. In $d=3$ the sound term, $\Delta R\approx1.944$, is slightly smaller than $d-1$, and it is the zero-frequency part which makes the slope negative. It needs only $R_0>d-1-\Delta R\approx0.056$, and the first term of \cref{eq:NStatic} gives $0.363$ by itself, so that the sign of the slope does not depend on the half-turn term, although its value does. In \cref{sec:States} we show that the same slope holds for the quench modeled by a tensionless end-of-the-world brane. As $d\to2$ the closed forms give $v_E\to1$ and $\Delta R\to1=d-1$, so that $a\to-R_0/2$. The vanishing slope of two-dimensional CFTs \cite{DeBoer:2018kvc} would follow if $R_0$ vanished in this limit, in which the bulk has no propagating gravitons, but we have not computed $R_0$ at $d=2$. 

\section{The R\'enyi membrane at first order in \texorpdfstring{$n-1$}{n-1}}
\label{sec:Membrane}

The computation of \cref{sec:Results} concerns one configuration, a half-space in the thermofield double. Its structure suggests a description on large scales, which applies to regions of other shapes. In this section we formulate this description for the thermofield double, and in \cref{sec:States} we extend it to other states.

\subsection{From the extremal surface to a membrane}
\label{sec:MembraneMotivation}

For the entanglement entropy the large-scale description is the membrane theory of \cite{Jonay:2018yei,Mezei:2018jco}. For regions and times large compared with $\beta$, the entropy is the minimum over codimension-one membranes $M$ in the boundary spacetime, anchored on $\partial A$ at time $t$, of
\begin{equation}\label{eq:VNMembrane}
S=s\int_MdA\,\frac{\mathcal E(\nu)}{\sqrt{1-\nu^2}}\,,
\end{equation}
where $\nu$ is the local velocity of the membrane and $\mathcal E(\nu)$ its tension. Holographically, the extremal surface lies inside the horizon away from its ends, and it is locally a slab, whose area density depends only on its velocity \cite{Mezei:2018jco,Mezei:2019zyt}. The tension is therefore $\mathcal E(\nu)=\sqrt{\gamma(\nu)}$ of \cref{eq:SlabRadius}.

At first order in $n-1$ we need, in addition, the capacity of the surface. We have seen that it has two parts of different origin, and they behave differently on large scales. The zero-frequency part comes from the bulk fluctuations at wavelengths of order $\beta$. Its correlations along the surface decay over distances of order $\beta$ (\cref{app:Locality}), so that the zero-frequency part of the capacity of a large surface is the sum of those of its pieces. It is therefore a correction to the local tension.

The sound term, on the other hand, comes from the long-wavelength fluctuations of the conserved densities, which travel at the speed of sound. These fluctuations correlate pieces of the surface at any distance which a sound wave can cross during the process, and the sound term is therefore a bilocal functional of the membrane.

\paragraph{Limits.} We take the limits in the following order. First, $G_N\to0$, so that the R\'enyi entropies at first order in $n-1$ are given by the variance of the area (\cref{sec:Capacity}). Then, we expand in $n-1$. Finally, we take the size of the region and the time large compared with $\beta$, at fixed ratios, and we keep the terms of $S$ and $C$ which grow linearly with them. The local velocity of the membrane is held fixed in the last limit.

\paragraph{Neglected terms.} Three contributions do not grow with the size of the membrane and are dropped. The first is the contribution of the legs through which the extremal surface reaches the boundary. Their shape does not depend on $t$, and as for the entanglement entropy \cite{Mezei:2016zxg} they add a constant, here to the variance, provided their correlation with the critical portion remains finite at long wavelengths, a condition which we verify in \cref{app:Legs}. In the membrane they are the ends of $M$ at $\partial A$.

The second contribution consists of the corrections from the curvature of the membrane and from gradients. A curved membrane is locally a slab only up to corrections of relative order $\beta$ over its radius of curvature, and the hydrodynamic correlators are used at leading order in gradients. The third are the correlations between the zero-frequency parts of distant pieces of the membrane, which decay as $e^{-D/\ell(\nu)}$ with their distance $D$, where $\ell(\nu)$ is of order $\beta$ away from the speed of sound (\cref{app:Locality}). The sound term, in contrast, is kept, since its correlations do not decay with distance and are limited only by causality.

\subsection{The prescription}
\label{sec:Prescription}

Let $M$ be the membrane which minimizes \cref{eq:VNMembrane}. At first order in $n-1$ we propose
\begin{equation}\label{eq:FirstOrderMembrane}
\begin{gathered}
S_n=s_n\int_MdA\,\frac{\mathcal E^{\rm loc}_n(\nu)}{\sqrt{1-\nu^2}}-\frac{n-1}2\,C_{\rm sound}[M]\,,\\
\mathcal E^{\rm loc}_n(\nu)=\mathcal E(\nu)\big[1+(n-1)\,a_0(\nu)\big]\,,\qquad a_0(\nu)=\frac{d-1-R_0(\nu)}2\,.
\end{gathered}
\end{equation}
The first term is a local membrane, corrected by the zero-frequency part $R_0(\nu)$ of the capacity of a slab in units of its entropy. The second term is the variance of the response of the entropy of the membrane to the long-wavelength fluctuations of the conserved densities, $C_{\rm sound}[M]=\braket{\delta S[M]^2}$, where only the terms which grow with the size of $M$ are kept.

To evaluate $C_{\rm sound}$ we need the coupling of the membrane to a slowly varying fluid, which was derived in \cite{Mezei:2019zyt}. At zeroth order in gradients the tension is weighted by the local entropy density, and the velocity of the membrane is measured with respect to the fluid. Linearizing this coupling around equilibrium gives the response
\begin{equation}\label{eq:MembraneResponse}
\delta S[M]=s\int_MdA\,\frac{\mathcal E(\nu)}{\sqrt{1-\nu^2}}\,\Big[\lambda\,\delta\varepsilon+\mu(\nu)\,\delta u_\perp\Big]\,,\qquad \lambda=\frac1{\varepsilon+P}\,,\qquad \mu(\nu)=-\frac{2(d-1)\,\nu}{d}\,,
\end{equation}
where $\delta u_\perp$ is the fluid velocity along the normal of the membrane. In a sound wave of phase velocity $\vph$ along the normal, $\delta u_\perp=\vph\,\delta\varepsilon/(\varepsilon+P)$, and the bracket becomes $\cpl(\nu,\vph)\,\delta\varepsilon$, which is the area density \eqref{eq:LambdaCoupling} of the tangent slab. Since $M$ minimizes the functional at $n=1$, its deformation at first order in $n-1$ changes $S_n$ only at second order, and \cref{eq:FirstOrderMembrane} is evaluated on the von Neumann membrane.

For a single planar membrane of velocity $\nu$ the sound term grows at a rate $\Delta R(\nu)$ in units of the entropy, and \cref{eq:FirstOrderMembrane} reduces to a local membrane,
\begin{equation}\label{eq:FirstOrderTension}
\begin{gathered}
S_n=s_n\int_MdA\,\frac{\mathcal E_n(\nu)}{\sqrt{1-\nu^2}}\,,\\
\mathcal E_n(\nu)=\mathcal E(\nu)\big[1+(n-1)\,a(\nu)\big]\,,\qquad a(\nu)=\frac{d-1-R_0(\nu)-\Delta R(\nu)}2\,.
\end{gathered}
\end{equation}
We refer to $\mathcal E_n$ as the planar R\'enyi tension. It is not, however, the tension of a general membrane. When distinct parts of a membrane are coupled by sound, as the two edges of the strip of \cref{sec:Strip}, the bilocal term must be evaluated in full.

\subsection{The planar tension}
\label{sec:PlanarTension}

\paragraph{The zero-frequency part.} Integrating along a slab selects the modes with $\omega=\nu k$, on which $\Phi_\nu$ is gauge invariant (\cref{sec:Slab}). These modes have nonzero frequency, so that the full two-point function \eqref{eq:InteriorRule} is needed, and
\begin{equation}\label{eq:RNu}
R_0(\nu)=4\,\mathcal E(\nu)\int_0^\infty dk\,N_\nu(k)\,,
\end{equation}
where $N_\nu(k)$ is the two-point function of $\Phi_\nu$ at $\omega=\nu k$. We obtain it from the interior two-point function \eqref{eq:InteriorRule} at $r_1=r_2=\rnu$, with $\Phi_\nu$ given by \cref{eq:PhiAlphaBeta}. The ingoing solution $\Zin$ is computed from a Frobenius series at the horizon and continued by numerical integration of \cref{eq:KIEquation}, and the source-free solution $\ZN$ from its series at large $r$, which fixes the coefficient $c$ of \cref{eq:ZNDecomposition} (\cref{app:Numerics}).

\paragraph{The sound term.} For a slab of velocity $\nu$ the relevant modes lie on the line $\omega=\nu k-\kappa$ with $\kappa\to0$. This line crosses the sound poles $\omega=\pm c_sk$ at $k=\kappa/(\nu\mp c_s)$, and with the coupling \eqref{eq:LambdaCoupling} at $\vph=\pm c_s$ we find
\begin{equation}\label{eq:DeltaRNu}
\Delta R(\nu)=2\pi\,\mathcal E(\nu)\,\frac{T(\varepsilon+P)}{c_s^2}\,\sum_\pm\frac{\cpl(\nu,\pm c_s)^2}{|\nu\mp c_s|}\,,
\end{equation}
which reduces to \cref{eq:DeltaR} at $\nu=0$.

\begin{figure}[t]
\centering
\includegraphics{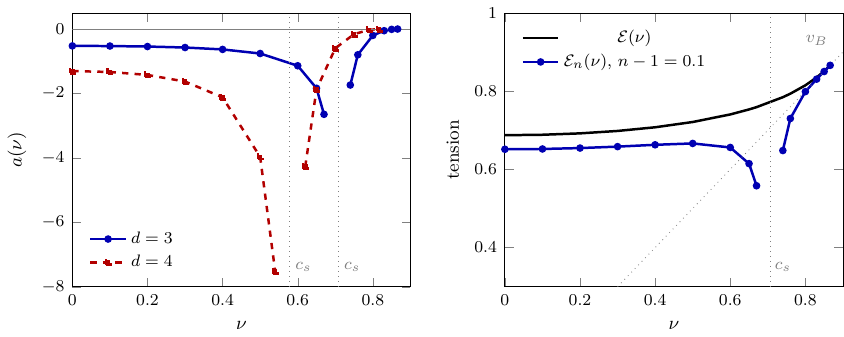}
\caption{(a) The first-order coefficient $a(\nu)$ of the planar R\'enyi tension, $\mathcal E_n=\mathcal E\,[1+(n-1)\,a]$, for $d=3$ and $d=4$, on a grid of velocities which stays at least $0.03$ away from the speed of sound (dotted lines), where $a\to-\infty$. At $\nu=v_B$, the right end of each curve, $a=0$. (b) The von Neumann tension $\mathcal E(\nu)$ and the planar R\'enyi tension at $n-1=0.1$ for $d=3$, together with the line $\mathcal E=\nu$ (dotted), to which $\mathcal E$ is tangent at $v_B$. Near the speed of sound the expansion in $n-1$ is not uniform, and the dip of $\mathcal E_n$ is only indicative.}
\label{fig:Tension}
\end{figure}

\Cref{fig:Tension} shows the coefficient $a(\nu)$ for $d=3,4$, and its values at a sample of velocities for $d=3,\dots,10$ are collected in \cref{app:Numerics}.

The planar tension has three properties which we would like to highlight.

\paragraph{The butterfly velocity.} At $\nu=v_B$ the slab lies on the horizon, where $\Phi_\nu$ vanishes for every $k$ by \cref{eq:HorizonAlphaBeta}. Hence, $R_0(v_B)=0$. Moreover, $\Phi_\nu$ vanishes linearly in $v_B-\nu$. At fixed $k$ the integrand of $R_0$ therefore vanishes as $(v_B-\nu)^2$, but the approach is not uniform in $k$, and the integral over $k$ picks up a logarithm from small $k$. Evaluating \cref{eq:RNu} at $v_B-\nu=10^{-3}$, $10^{-4}$ and $10^{-5}$, we find that $R_0/(v_B-\nu)^2$ grows linearly in $\log\frac1{v_B-\nu}$. A fit of these three values to $R_0\approx C\,(v_B-\nu)^2\log\frac1{v_B-\nu}$ gives $C\approx20$ for $d=3$ and $C\approx17$ for $d=4$. Hence also $R_0'(v_B)=0$.

The sound term \eqref{eq:DeltaRNu} gives $\Delta R(v_B)=d-1$ exactly. Therefore, $a(v_B)=0$ and
\begin{equation}\label{eq:TensionAtvB}
\mathcal E_n(v_B)=\mathcal E(v_B)=v_B\,.
\end{equation}
At the butterfly velocity the R\'enyi tension takes its von Neumann value. This agrees with the general constraint $\mathcal E^{(n)}(v_B)=v_B$ on R\'enyi membrane tensions \cite{Jonay:2018yei,Mezei:2025fcd}, which here follows from the vanishing of the area density on the horizon.

\paragraph{The speed of sound.} The sound term \eqref{eq:DeltaRNu} diverges as $\nu\to c_s$, since the line $\omega=\nu k$ selected by the slab becomes parallel to one branch of the sound cone. The zero-frequency part $R_0(\nu)$ diverges as well, since its integrand develops the narrow sound peak of \cref{sec:SoundTerm}.

The physical origin of this divergence is the following. A slab which moves at the speed of sound travels together with a sound wave. The same fluctuation then remains on the surface instead of crossing it, its contributions add coherently, and the capacity grows faster than linearly with the length of the slab. The expansion in $n-1$ is therefore not uniform in $\nu$, and near $c_s$ it holds only while $(n-1)R(\nu)\ll1$.

In addition, the correlation length of the zero-frequency part grows as $\ns/(2|c_s-\nu|)$ (\cref{app:Locality}), so that this part ceases to be local in a window $|\nu-c_s|\lesssim\ns/t$, where $t$ is the duration of the process. The first-order membrane applies to membranes whose velocities stay out of this window. The speed of sound is thus a special velocity for the growth of R\'enyi entropies, which it is not for the entanglement entropy.

We conjecture that the divergence at the speed of sound is a property of the expansion in $n-1$ and not of the R\'enyi entropies themselves. For $n>1$ the R\'enyi entropies are non-negative and do not increase with $n$, so that the R\'enyi tension at finite $n$ obeys $0\leq s_n\mathcal E^{(n)}(\nu)\leq s\,\mathcal E(\nu)$. The lower bound keeps it finite at the speed of sound, where its first-order coefficient diverges to $-\infty$. The divergence of its first-order coefficient would then indicate that near $c_s$ the R\'enyi tension is not analytic in $n$ at $n=1$. We have not tested this conjecture, which would require the R\'enyi entropies of a moving slab at finite $n$.

\paragraph{The sign.} At every velocity which we have computed $a(\nu)<0$. The coefficient decreases from $a(0)$, diverges to $-\infty$ at $c_s$, and increases to zero at $v_B$. In the Brownian SYK chain the R\'enyi tensions are ordered, $\mathcal E^{(3)}\leq\mathcal E^{(2)}$, with equality at the butterfly velocity \cite{Mezei:2025fcd}, and the planar tension shares this structure at first order.

\subsection{Non-locality}
\label{sec:MembraneChecks}

For a general membrane the sound term is the double integral over $M\times M$ of the long-wavelength correlator of the conserved densities, weighted by \cref{eq:MembraneResponse}. The R\'enyi entropy at first order in $n-1$ is therefore not the integral of a local tension. In this paper we evaluate the sound term in one configuration with two distinct pieces, two parallel sheets at rest, which is the membrane of a strip before saturation (\cref{sec:Strip}). In thermal equilibrium the correlator of the conserved densities is stationary, and two such sheets, which sound crosses in a time $t_{12}$, are coupled through the kernel
\begin{equation}\label{eq:SoundKernel}
\int\frac{d\kappa}{2\pi}\,\frac{4\sin^2(\kappa L/2)}{\kappa^2}\cos(\kappa\,t_{12})=\max(L-t_{12},0)\,,
\end{equation}
where $L$ is the duration of the process. Sound waves emitted by one sheet reach the other after the time $t_{12}$, and from then on the two sheets contribute to the capacity as if they were a single one.

\begin{figure}[t]
\centering
\includegraphics{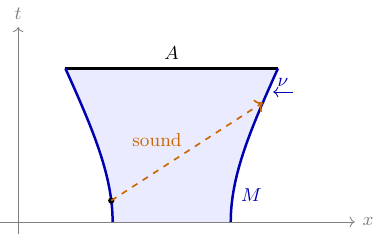}
\caption{A membrane $M$ in the boundary spacetime for a region $A$ with a curved boundary, schematically. Each piece moves with a local velocity $\nu$ and costs the local tension $\mathcal E^{\rm loc}_n(\nu)$. At first order in $n-1$ sound waves (dashed) couple distant pieces of the membrane. For such membranes the sound term has not been evaluated.}
\label{fig:Membrane}
\end{figure}

The membrane of a region with a curved boundary, on the other hand, is not made of parallel sheets. Its pieces tilt inward as time grows (\cref{fig:Membrane}), and they move with respect to each other. We have not evaluated the sound term for such membranes. We expect the same physics to apply: two pieces of the membrane become correlated once a sound wave emitted by one of them has reached the other, and the kernel \eqref{eq:SoundKernel} is replaced by one which depends on their relative position and velocity.

\subsection{Two consistency checks}
\label{sec:MembraneConsistency}

We close this section with two consistency checks of the first-order membrane. The first compares it with the half-space, from which it was built, and the second with the saturated entropy of a finite region.

\paragraph{The R\'enyi entanglement velocity.} For the half-space in the thermofield double the von Neumann membrane is the plane $x=0$, a slab with $\nu=0$. Its sound term is that of a single planar sheet, so that \cref{eq:FirstOrderTension} applies, and it gives $v_E^{(n)}=\mathcal E_n(0)=v_E[1+a\,(n-1)]$, which is the result \eqref{eq:vnResult}. This is a consistency check and not an independent test, since the slab at $\nu=0$ is the critical portion.

\paragraph{Saturation.} When the entropy of a finite region saturates, the extremal surface runs along the horizon of the final state, and the entropy is $s$ times the volume of the region \cite{Hartman:2013qma}. In the membrane this portion is a horizontal segment \cite{Mezei:2018jco} or, as argued in \cite{Jiang:2024tdj}, a cone with slopes $v_B$, which costs the same since $\mathcal E(v_B)=v_B$.

The slab at the butterfly velocity also lies on the horizon, and for it $R(v_B)=\Delta R(v_B)=d-1$. This is the ratio $C/S=-2\,\partial_n(s_n/s)|_{n=1}=d-1$ of the Gibbs state, by \cref{eq:snOvers}. A surface which runs along the horizon therefore carries the R\'enyi density $s_n$. Its area fluctuates as the entropy of the region, i.e., as $\delta E_A/T$, where $E_A$ is the energy contained in the region, since $ds/d\varepsilon=1/T$. In the Gibbs state the variance of $E_A$ is $T^2c_V$ times the volume, where $c_V=(d-1)s$ is the heat capacity per unit volume, and the ratio $C/S$ is again $c_V/s=d-1$. At late times $S_n$ therefore approaches $s_n$ times the volume of the region. This is the value assumed in the normalization \eqref{eq:RenyiVelocityDef}, with which the first-order membrane is thus consistent.

The approach to this value is not immediate, however. In the thermofield double the energy of the region remains correlated with the energy of its copy on the other side until sound has crossed the region. For a strip whose entropy saturates before sound crosses it, this correlation lowers $S_n$ for some time after saturation, as we show in \cref{sec:Strip}.

\section{The strip}
\label{sec:Strip}

\begin{figure}[t]
\centering
\includegraphics{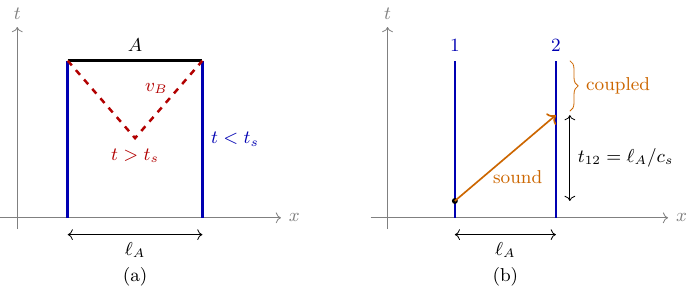}
\caption{The membrane of a strip of width $\ell_A$. (a) Before saturation the membrane consists of two sheets at rest, one at each edge (solid). After saturation it joins the two edges (dashed). With $\mathcal E(v_B)=v_B$, the membrane drawn here, with slopes $v_B$, costs the same as a horizontal segment. (b) In $d=3$ the two sheets are coupled by sound before saturation. Sound waves emitted by sheet $1$ reach sheet $2$ after the time $t_{12}=\ell_A/c_s$, and from then on the two sheets are correlated, which is the origin of the kernel \eqref{eq:SoundKernel}.}
\label{fig:StripMembrane}
\end{figure}

As an application of the first-order membrane, let $A$ be a strip of width $\ell_A$ in each copy of the thermofield double, in the regime $t,\ell_A\gg\beta$. For the entanglement entropy the membrane has two phases \cite{Hartman:2013qma,Mezei:2018jco}. Before saturation it consists of two planar sheets with $\nu=0$, one at each edge of the strip, and the entropy grows at twice the rate of a half-space. After saturation the membrane joins the two edges of the strip, and the entropy is the thermal entropy of the region. Since the edges are planar, the sheets do not tilt before saturation, and the membrane jumps from one phase to the other at the saturation time $t_s=\ell_A/(2v_E)$ (\cref{fig:StripMembrane}).

\subsection{Sound across the strip}

At first order in $n-1$ the two sheets are coupled by sound. Each critical portion has length $L=2t$ in $v$, and sound takes a time $t_{12}=\ell_A/c_s$ to travel from one sheet to the other. By \cref{eq:SoundKernel} their cross-correlation starts to grow at the time
\begin{equation}\label{eq:tStar}
t_*=\frac{\ell_A}{2c_s}\,,
\end{equation}
after which the sound term of the pair grows at twice the rate of two independent sheets. Before saturation the growth rate of $S_n$ is therefore
\begin{equation}\label{eq:StripRate}
\partial_tS_n=4\,v_E\,s_n\,V_y\times
\begin{cases}
1+(n-1)\,a\,, & t<t_*\,,\\[2pt]
1+(n-1)\big(a-\tfrac12\Delta R\big)\,, & t_*<t<t_s\,,
\end{cases}
\end{equation}
where $a$ is the slope of \cref{eq:vnResult}.

After saturation the extremal surface consists of two pieces, one in each copy of the thermofield double, which run along the horizon \cite{Hartman:2013qma}. As discussed in \cref{sec:MembraneConsistency}, the area of each piece fluctuates as $\delta E/T$, where $E$ is the energy contained in the corresponding copy of the strip, $A_L$ or $A_R$. The capacity of the saturated phase is therefore the variance of $(E_{A_L}+E_{A_R})/T$, and it contains the covariance of the energies of the two copies. In writing it in this form we assume that the two pieces of the surface are correlated as the energies of the two copies of the strip at the boundary time $t$, which is the identification of \cref{sec:MembraneConsistency} applied to each piece. We have not computed the correlator of the areas of the two pieces in gravity.

In the thermofield double at boundary times $(t,t)$, the correlator of an operator on the left with an operator on the right is the thermal correlator continued to the time separation $2t-i\beta/2$. In terms of the spectral function $\rho_{\varepsilon\varepsilon}(\omega)$ of the energy density its weight is $\rho_{\varepsilon\varepsilon}(\omega)/2\sinh(\beta\omega/2)$ \cite{Herzog:2002pc}, which differs from the weight $\rho_{\varepsilon\varepsilon}(\omega)\coth(\beta\omega/2)/2$ of the symmetrized correlator only at order $(\beta\omega)^2$. At long wavelengths the covariance is therefore given by the symmetrized correlator of the energy density at the time separation $2t$. In linearized ideal hydrodynamics this correlator is $T^2c_V$ times two sound fronts which move with velocities $\pm c_s$, and integrating it over the two copies of the strip we find
\begin{equation}\label{eq:StripSatCapacity}
C_{\rm sat}=2c_V\,\ell_AV_y+2c_V\max(\ell_A-2c_st,0)\,V_y\,.
\end{equation}
The second term is the covariance of the two copies. It is nonzero as long as the fronts have traveled less than $\ell_A$ during the time $2t$, and it vanishes at the time $t_*$ of \cref{eq:tStar}. The coupling of the two edges and the correlation of the two copies of the strip thus come from the same correlator at the time separation $2t$. The first evaluates it at the distance $\ell_A$ and the second inside the strip, so that one of them sets in when the other ends. By \cref{eq:FirstOrderRenyi}, the saturated branch of the R\'enyi entropies is
\begin{equation}\label{eq:StripSaturated}
S_n=2\,s_n\,\ell_AV_y-(n-1)\,c_V\max(\ell_A-2c_st,0)\,V_y\,.
\end{equation}
Equating the two branches gives the saturation time of the R\'enyi entropies,
\begin{equation}\label{eq:StripSaturation}
t_s^{(n)}=t_s\big[1-a\,(n-1)\big]+(n-1)\,\frac{\Delta R}2\,\max(t_s-t_*,0)-(n-1)\,\frac{d-1}2\,t_s\max\Big(1-\frac{t_s}{t_*},0\Big)\,,
\end{equation}
in which at most one of the last two terms is nonzero.
As discussed in \cref{sec:Capacity}, near the saturation transition the first-order treatment fails in a window which shrinks as $G_N\to0$, and \cref{eq:StripSaturation} is understood outside this window.

Whether the second regime of \cref{eq:StripRate} exists depends on the ratio
\begin{equation}\label{eq:tRatio}
\frac{t_*}{t_s}=\frac{v_E}{c_s}=v_E\sqrt{d-1}\,,
\end{equation}
which is the combination that decided the sign of the slope in \cref{sec:Slope}. It is $0.972$ for $d=3$ and larger than one for every $d\geq4$.

Only in $d=3$, therefore, do sound waves cross the strip before its entropy saturates. In that case the slope of the growth rate of $S_n$ jumps at $t_*\approx0.972\,t_s$ from $a\approx-0.523$ to $a-\Delta R/2\approx-1.495$. The covariance of the two copies has vanished at saturation, and the saturation time is
\begin{equation}\label{eq:StripD3}
t_s^{(n)}=t_s\big[1+0.550\,(n-1)\big]\qquad(d=3)\,,
\end{equation}
of which $0.523$ comes from the R\'enyi entanglement velocity and $0.027$ from the sound coupling of the two edges.

For $d\geq4$ the entropy saturates before sound crosses the strip. The two edges are then not coupled before saturation, but the two copies of the strip are still correlated at $t_s$. Using $-a=(R_0+\Delta R-d+1)/2$ and $\Delta R=(d-1)\,v_E/c_s$, \cref{eq:StripSaturation} gives
\begin{equation}\label{eq:StripD4}
t_s^{(n)}=t_s\Big[1+(n-1)\Big(\frac{R_0}2+\frac{(d-1)(v_E-c_s)^2}{2\,v_Ec_s}\Big)\Big]\qquad(d\geq4)\,.
\end{equation}
The coefficient of $n-1$ is $1.202$ for $d=4$ and $1.999$ for $d=5$. It is smaller than the value $-a$ which the R\'enyi entanglement velocity alone would give by $(d-1)(1-c_s/v_E)/2$, i.e., by $0.104$ and $0.302$, since the covariance of the two copies lowers the saturated branch. After the transition $S_n$ has not yet reached its final value. It keeps growing at the rate $2(n-1)\,c_Vc_s\,V_y$ until $t_*$, when the covariance of the two copies has decayed, and the total increase is $(n-1)(d-1)(1-c_s/v_E)\,s\,\ell_AV_y$, i.e., $0.208\,(n-1)\,s\,\ell_AV_y$ for $d=4$. For $d\geq4$ the growth of $S_n$ has therefore three regimes, the linear growth up to $t_s^{(n)}$, a slower growth up to $t_*$, and the saturated value $2s_n\ell_AV_y$.

Since $R_0>0$, the coefficient in \cref{eq:StripD4} is positive, as is the one in \cref{eq:StripD3}. In every dimension the R\'enyi entropies with $n>1$ therefore saturate later than the entanglement entropy.

\subsection{The approach to the scaling limit}

As for any membrane, \cref{eq:StripRate,eq:StripSaturation} hold in the strict scaling limit. At finite $\ell_A$ the attenuation of sound smooths the onset of the cross term into a front of width $\sqrt{\ns\,\ell_A/c_s^3}$ in $L$. The relative width of the front decreases only as $(\beta/\ell_A)^{1/2}$, while for $d=3$ the window $t_s-t_*$ is only $0.028\,t_s$. The transition is therefore sharp only for very wide strips, while the slope of $t_s^{(n)}$ approaches its scaling value as $\beta/\ell_A$, with a large coefficient (\cref{app:Numerics}).

\begin{figure}[t]
\centering
\includegraphics{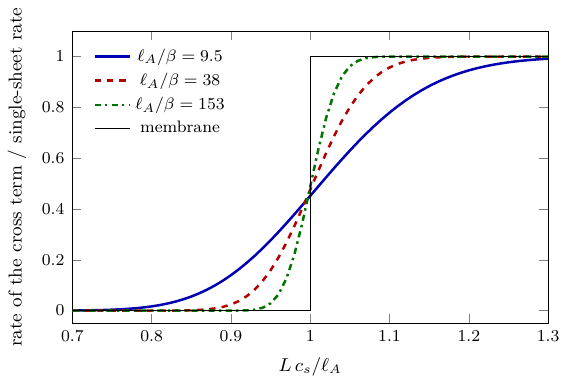}
\caption{The onset of the sound coupling between the two edges of a strip of width $\ell_A$ for $d=3$. In the scaling limit the growth rate of the cross term is a step at $L=\ell_A/c_s$. At finite $\ell_A$ the attenuation of sound smooths the step into a front.}
\label{fig:StripFront}
\end{figure}

We have computed the cross term at finite $\ell_A$ for $d=3$ (\cref{fig:StripFront}). In real time, the symmetrized correlator of the energy density of linearized hydrodynamics, i.e., the Fourier transform in $\omega$ of $(\frac{k^2}{d-1})^2G^\MZ_{\rm sym}$ of \cref{eq:GSym}, is
\begin{equation}\label{eq:GeeTime}
G_{\varepsilon\varepsilon}(u,k)=\frac{T(\varepsilon+P)}{c_s^2}\,e^{-\Gamma k^2|u|}\Big[\cos\Omega u+\frac{\Gamma k^2}{\Omega}\sin\Omega|u|\Big]\,,\qquad \Gamma=\frac{\ns}2\,,\qquad \Omega=\sqrt{c_s^2k^2-\Gamma^2k^4}\,.
\end{equation}
The cross term $X$ of two sheets at distance $\ell_A$, each of length $L$, then grows at the rate
\begin{equation}\label{eq:CrossRate}
\partial_LX=\frac{2c_s^3}{T(\varepsilon+P)}\int\frac{dk}{2\pi}\,\cos(k\ell_A)\int_0^Ldu\,G_{\varepsilon\varepsilon}(u,k)\,,
\end{equation}
in units of the growth rate of the sound term of a single sheet. In the scaling limit $\partial_LX$ is the step $\theta(L-\ell_A/c_s)$ which follows from \cref{eq:SoundKernel}.

The covariance of the two copies of the strip in the saturated phase is smoothed in the same way. In units of $T^2c_V\,V_y$ it is
\begin{equation}\label{eq:CovLR}
Y(t,\ell_A)=\frac{c_s^2}{T(\varepsilon+P)}\int\frac{dk}{2\pi}\,\frac{4\sin^2(k\ell_A/2)}{k^2}\,G_{\varepsilon\varepsilon}(2t,k)\,,
\end{equation}
which is $\max(\ell_A-2c_st,0)$ in the scaling limit. The saturation time is then
\begin{equation}\label{eq:StripSaturationX}
t_s^{(n)}=t_s\big[1-a\,(n-1)\big]+(n-1)\,\frac{\Delta R}4\,X(2t_s,\ell_A)-(n-1)\,\frac{d-1}2\,t_s\,\frac{Y(t_s,\ell_A)}{\ell_A}\,,
\end{equation}
which reduces to \cref{eq:StripSaturation} for $X=2\max(t_s-t_*,0)$ and $Y=\max(\ell_A-2c_st_s,0)$.

We evaluate the integrals in \cref{eq:CrossRate,eq:CovLR} numerically for $d=3$ and $d=4$. Linear hydrodynamics applies only at $k\ll T$, and its equal-time correlator does not depend on $k$, so that we regulate the integral over $k$ with a factor $e^{-k^2/k_c^2}$, on which the result does not depend for $k_c\gtrsim4$. In linearized hydrodynamics $\Omega$ and $\Gamma k^2$ are the real part and minus the imaginary part of the pole $\omega=\pm\Omega-i\Gamma k^2$. To include the dispersion of the gravitational sound mode for $d=3$ we replace them in \cref{eq:GeeTime} by those of the frequency of the sound quasinormal mode of \cref{eq:KIEquation}, and we keep the equal-time weight $T(\varepsilon+P)/c_s^2$.

The onset lies at $L=\ell_A/c_s$, where the rate is close to half of its final value ($0.45$ at $\ell_A/\beta=9.5$, tending to one half as $\ell_A$ grows), and the final rate is that of a single sheet. Since the front reaches the far edge before $t_*$, the coupling of the two edges contributes more to $t_s^{(n)}$ at finite $\ell_A$ than in the scaling limit. The covariance of the two copies, in turn, has a tail after $t_*$ of the same width, which reaches past $t_s$ and lowers the saturated branch. The second effect is the larger one, so that the sound part of the slope of $t_s^{(n)}/t_s$, which is $0.027$ in the scaling limit, is $0.014$, $0.023$ and $0.026$ at $\ell_A/\beta=9.5$, $38$ and $153$, and it approaches its scaling value from below (\cref{app:Numerics}). The gravitational dispersion of the sound mode changes the cross term by less than $2\%$ for the widths of \cref{fig:StripFront}, and its effect decreases as $\ell_A$ grows. We have not computed its effect on the covariance $Y$.

For $d\geq4$ the covariance of the two copies contributes already in the scaling limit, and at finite $\ell_A$ both terms of \cref{eq:StripSaturationX} are smoothed. For $d=4$ the sound part of the slope of $t_s^{(n)}/t_s$, i.e., its difference from $-a$, is $-0.122$, $-0.108$ and $-0.105$ at $\ell_A/\beta=9.5$, $38$ and $153$, and $-0.104$ in the scaling limit.

The effect in $d=3$ is thus numerically small, and it is sharp only for strips wider than about a hundred thermal lengths. It is nonetheless a qualitative prediction of the membrane: the speed of sound sets a time scale for the growth of R\'enyi entropies which the entanglement entropy does not see.

\section{Other states}
\label{sec:States}

The two parts of $R$ depend on the state in different ways. The zero-frequency part comes from the fluctuations at the scale $\beta$, which relax on a time of order $\beta$. After local thermalization they are those of the Hartle--Hawking state of the black brane, so that the zero-frequency part is the same for every state which thermalizes locally to the same temperature. The sound term, in contrast, is set by the long-wavelength fluctuations of the energy and momentum densities. These densities are conserved, and their fluctuations therefore remember the initial state.

\subsection{The sound term in a general state}

We assume that the long-wavelength fluctuations of the state are described by linear ideal hydrodynamics, and we characterize them by the equal-time structure factors $S_\varepsilon$ and $S_\pi$ of the energy and momentum densities at $k\to0$. The energy density at the position of the critical portion then evolves as
\begin{equation}\label{eq:EnergyEvolution}
\delta\varepsilon_k(v)=\delta\varepsilon_k\cos(c_skv)-\frac{i\,\pi_k}{c_s}\sin(c_skv)\,,
\end{equation}
where $\delta\varepsilon_k$ and $\pi_k$ are the initial energy and longitudinal momentum densities, and the variance of $\int_0^Ldv\,\delta\varepsilon$ grows as $L\,(c_s^2S_\varepsilon+S_\pi)/(2c_s^3)$. For thermal fluctuations, $S_\varepsilon=T^2c_V$ and $S_\pi=T(\varepsilon+P)$, this rate is the right-hand side of \cref{eq:Jee}. Hence, in a general state,
\begin{equation}\label{eq:SigmaState}
\Delta R\to\sigma\,\Delta R\,,\qquad \sigma\equiv\frac{c_s^2S_\varepsilon+S_\pi}{2\,T(\varepsilon+P)}\,,
\end{equation}
with $\sigma=1$ for the thermofield double. Since $S_\varepsilon$ and $S_\pi$ are variances, $\sigma\geq0$.

We can now ask in which states the slope is negative. The slope $a$ is negative if and only if
\begin{equation}\label{eq:SigmaStar}
\sigma>\sigma_*\equiv\frac{d-1-R_0}{\Delta R}\,.
\end{equation}
From \cref{tab:R} we find $\sigma_*\approx0.462$, $0.190$ and $0.0232$ for $d=3,4,5$, and $\sigma_*<0$ for $d\geq6$. Within our assumptions, for $d\geq6$ the R\'enyi entanglement velocity decreases with $n$ in every state. For $d\leq5$ it decreases unless the long-wavelength energy and momentum fluctuations of the state are smaller than about half of the thermal ones in $d=3$, and much smaller for $d=4,5$. Let us stress the two assumptions behind this statement. The state thermalizes locally to the same temperature, so that $R_0$ is unchanged, and its long-wavelength fluctuations are described by linear hydrodynamics, so that \cref{eq:SigmaState} holds.

\paragraph{The membrane in a general state.} In the membrane of \cref{sec:Membrane} the state enters only through the correlator of the conserved densities in the sound term. The local tension comes from the Hartle--Hawking fluctuations at the scale $\beta$, and it is the same for every state which thermalizes locally to the same temperature. For a state with structure factors $S_\varepsilon$ and $S_\pi$ the correlator of the energy density along a sheet of the membrane splits into a stationary part, which depends on $v-v'$ and equals $\sigma$ times the thermal one, and a part which depends on $v+v'$. The contribution of the second part to the kernel \eqref{eq:SoundKernel} is bounded as $L\to\infty$, and it drops out of the growth rate. The sound term of a single sheet is therefore multiplied by $\sigma$.

The second part does matter when two distant pieces are coupled, and in the saturated phase. Its size is
\begin{equation}\label{eq:RhoState}
\tilde\sigma\equiv\frac{c_s^2S_\varepsilon-S_\pi}{2\,T(\varepsilon+P)}\,,
\end{equation}
which vanishes for thermal fluctuations.

Consider a strip in a state prepared at $t=0$ on one side, such as a global quench, whose membrane starts at the initial state, so that each sheet has length $t$. The stationary part of the correlator couples the two edges only after $t=2t_*$, and the coupling at $t_*<t<2t_*$ comes from the second part, with the factor $\tilde\sigma$. In the saturated phase the energy contained in the strip has the variance $T^2c_V[\sigma\,\ell_A+\tilde\sigma\max(\ell_A-2c_st,0)]\,V_y$. Its first term changes the late-time value of $S_n$ by $-(n-1)(\sigma-1)\,c_V\ell_AV_y/2$, and its second term is the analog of the covariance of the two copies in \cref{eq:StripSatCapacity}.

Repeating the steps of \cref{sec:Strip} for this state we find
\begin{equation}\label{eq:StripSaturationState}
t_s^{(n)}=t_s\big[1-a\,(n-1)\big]+(n-1)\,\tilde\sigma\,\frac{\Delta R}2\max(t_s-t_*,0)-(n-1)\,\frac{d-1}2\,t_s\Big[\sigma-1+\tilde\sigma\max\Big(1-\frac{t_s}{t_*},0\Big)\Big]\,,
\end{equation}
with $a$ the slope in the state under consideration. For the quenches discussed below $S_\pi=0$, hence $\tilde\sigma=\sigma$, and the coupling of the edges is multiplied by $\sigma$, as for a single sheet. For the quench modeled by a tensionless brane we find $\sigma=1$, and \cref{eq:StripSaturationState} then coincides with \cref{eq:StripSaturation}, as it should, since its extremal surface is half of the two-sided one.

\subsection{Examples}

\paragraph{Global quenches.} For the state $e^{-\beta_0H/4}\ket B$ of \cite{Calabrese:2005in}, translation invariance gives $S_\pi=0$. The energy fluctuations follow from the partition function on a strip of width $\tau$, $\ln Z_{\rm strip}(\tau)\propto\tau^{1-d}$, which gives $S_\varepsilon=2T^2c_V/(\beta_0T)$, where $T$ is the final temperature. Therefore, $\sigma=1/(\beta_0T)$. For the quench modeled by a tensionless end-of-the-world brane \cite{Hartman:2013qma}, $\ln Z_{\rm strip}(\tau)=\frac12\ln Z_{\rm th}(2\tau)$, hence $\beta_0T=1$ and $\sigma=1$. The one-sided quench has the slope of the thermofield double.

This is consistent with the construction of \cite{Hartman:2013qma} (see also \cite{Mezei:2016zxg}): the brane lies on the reflection-symmetric slice of the two-sided geometry, and the extremal surface is half of the two-sided one (\cref{fig:Penrose}). Since the tensionless brane imposes $K_{ab}=0$, which the perturbations even under the reflection satisfy, the bulk two-point function in the one-sided geometry is the image sum of the two-sided one. The variance of the half surface is therefore half that of the full surface, and the whole growth rate, not only its sound term, equals that of the thermofield double. Branes with tension change $\beta_0T$, and we leave them for future work.

\paragraph{Chaotic eigenstates.} Consider a system of length $L_{\rm sys}$ in the direction $x$, in an eigenstate of the energy and of the momentum. The conservation of the total energy reduces the energy fluctuations of a region which is a fraction $f$ of the system by the factor $1-f$, which at first order in $n-1$ accounts for the corrections to the R\'enyi entropies of eigenstates found in \cite{Lu:2017tbo}. The sound term, however, does not probe the total energy of the region. It probes the energy which sound brings to the critical portion, i.e., the fluctuations on the scale $c_st$, and in an eigenstate these are thermal except for the mode $k=0$, which is absent. Removing this mode from the variance of $\int_0^Ldv\,\delta\varepsilon$ reduces it by the factor $1-c_sL/L_{\rm sys}$, and its growth rate by $1-2c_sL/L_{\rm sys}$, so that with $L=2t$
\begin{equation}\label{eq:SigmaEigenstate}
\sigma=1-\frac{4c_s\,t}{L_{\rm sys}}\,.
\end{equation}
At times short compared with $L_{\rm sys}/c_s$ the slope is therefore that of the thermofield double. For a strip of width $fL_{\rm sys}$, which saturates at $t_s=fL_{\rm sys}/(2v_E)$, the factor at saturation is $\sigma=1-2c_sf/v_E$. For $f\leq\frac14$ it stays above $\sigma_*$ in every dimension, while for $f=\frac12$ it falls to $-0.029$ and $0.069$ in $d=3,4$, below $\sigma_*$. The negative value does not contradict $\sigma\geq0$ in \cref{eq:SigmaState}, since in an eigenstate $\sigma$ is the growth rate of the variance of $\int_0^Ldv\,\delta\varepsilon$ in units of the thermal one, and not a ratio of structure factors. Without the mode $k=0$ this variance stays positive but grows more slowly than linearly, and it decreases once $L=2t$ exceeds $L_{\rm sys}/2c_s$. For a region which is a sizable fraction of the system the slope of chaotic eigenstates can therefore change sign before saturation in $d=3,4$.

\section{Discussion}
\label{sec:Discussion}

We have computed the growth of the R\'enyi entropies of a holographic plasma at first order in $n-1$, and we have described it on large scales by a membrane with a local tension and a bilocal sound term. Before discussing the implications and the open questions, we formulate a conjecture for finite $n$ which these results suggest.

\subsection{A conjecture for the R\'enyi membrane at finite \texorpdfstring{$n$}{n}}
\label{sec:Conjecture}

The two parts of the first-order membrane have different origins. The correction to the local tension comes from the fluctuations of the area at the scale $\beta$, which are short-ranged. The bilocal sound term comes from the long-wavelength fluctuations of the conserved densities of the state, which the membrane feels through its coupling to the fluid \cite{Mezei:2019zyt}. This structure suggests the following form for finite $n$.

Let us regard the state, on scales large compared with $\beta$, as a statistical ensemble of slowly varying hydrodynamic configurations $\varepsilon(x)$ and $u^\mu(x)$, distributed with a large-deviation functional $I[\varepsilon,u]$, so that the probability of a configuration is $e^{-I}$. In each configuration the entanglement entropy of the region is given by the membrane in the corresponding fluid background \cite{Mezei:2019zyt}. Suppose that the R\'enyi entropy of the ensemble is dominated, as for a classical mixture of macrostates, by
\begin{equation}\label{eq:Mixture}
e^{(1-n)S_n}\simeq\int\mathcal D\varepsilon\,\mathcal Du\;e^{-I[\varepsilon,u]+(1-n)\,S^{\rm loc}_n[\varepsilon,u]}\,,
\end{equation}
where $S^{\rm loc}_n$ is the membrane with a local R\'enyi tension. For $n>1$ we then conjecture
\begin{equation}\label{eq:Conjecture}
S_n\simeq\min_{\varepsilon,u}\Big\{S^{\rm loc}_n[\varepsilon,u]+\frac{I[\varepsilon,u]}{n-1}\Big\}\,,\qquad S^{\rm loc}_n[\varepsilon,u]=\min_M\int_MdA\,s_n(\varepsilon)\,\frac{\mathcal E_n^{\rm loc}(\nu)}{\sqrt{1-\nu^2}}\,,
\end{equation}
with the velocity $\nu$ measured with respect to the fluid. The R\'enyi entropy is a membrane minimization nested in a minimization over the conserved densities, and the second minimization is weighted by $1/(n-1)$.

\paragraph{Consistency at first order.} Near $n=1$ the minimizing configuration is close to the typical one. The functional $I$ is then quadratic in the fluctuations $\delta\phi$ of the conserved densities, $I\simeq\frac12\,\delta\phi\cdot\mathcal C^{-1}\cdot\delta\phi$, where $\mathcal C$ is their covariance, and $S^{\rm loc}_n$ changes by the linear response $\delta S$ of \cref{eq:MembraneResponse}. The minimization over $\delta\phi$ gives
\begin{equation}\label{eq:ConjectureFirstOrder}
S_n\simeq S^{\rm loc}_n-\frac{n-1}2\,\delta S\cdot\mathcal C\cdot\delta S\,.
\end{equation}
The second term is $-\frac{n-1}2$ times the variance of the response of the membrane to the hydrodynamic fluctuations, which is $C_{\rm sound}[M]$. \Cref{eq:Conjecture} therefore reproduces the first-order membrane \eqref{eq:FirstOrderMembrane}. It also reproduces the strip of \cref{sec:Strip}, including the saturated phase, provided the covariance $\mathcal C$ contains the correlation between the conserved densities of the two copies of the thermofield double, which gives the second term of \cref{eq:StripSatCapacity}. It also reproduces the dependence on the state of \cref{sec:States}, since \cref{eq:SigmaState} is the statement that the Gaussian part of $I$ is set by the long-wavelength structure factors of the state.

\paragraph{Implications.} Two ingredients of \cref{eq:Conjecture} are not known at present. The local tension at finite $n$ requires the backreaction of the cosmic brane in the real-time geometry, and we do not know the large-deviation functional of a holographic plasma beyond Gaussian order. A first step beyond this order is the cubic influence functional of the plasma, which was recently derived from Einstein gravity on the grSK geometry \cite{Ammon:2026zla}, where in the channels evaluated the interactions of the hydrodynamic modes reproduce those of ideal hydrodynamics at leading order in gradients. For the SYK lattice the effective action of fluctuating hydrodynamics has been derived from the microscopic model \cite{Bucca:2026xmh}, and in charge-conserving dynamics hydrodynamic large deviations control the lifetime of quantum coherences \cite{McCulloch:2026pra}. The form of \cref{eq:Conjecture} nevertheless has qualitative consequences. First, at finite $n$ the R\'enyi entropies are not the integral of a local tension, since the second term couples distant parts of the membrane through the conserved densities.

Second, for $n>1$ the minimization favors configurations in which the membrane crosses regions of depleted energy density, at a cost $I/(n-1)$ which decreases as $n$ grows. This is reminiscent of the rare events in the dynamics of the conserved densities which are behind the sub-ballistic growth of $S_{n>1}$ in systems with a diffusive conserved charge \cite{Rakovszky:2019oht,Huang:2019hts,Lastres:2026nrt}. At first order in $n-1$ we expect such events to contribute at order $N^0$ in a holographic plasma, so that they do not compete with the growth of order $N^2$ which we compute. Whether a similar effect modifies the linear growth of holographic R\'enyi entropies at finite $n$, a question raised in \cite{Rakovszky:2019oht}, depends on the non-Gaussian part of $I$.

Third, the conjecture suggests how the divergence of the first-order tension at the speed of sound is resolved. We expect that at finite $n$ the R\'enyi entropy of a membrane moving at $c_s$ is dominated by a rare sound pulse which travels with the membrane, a configuration which is not accessible to the expansion in $n-1$.

\subsection{Implications and open questions}

In two-dimensional CFTs and in free scalar field theories the R\'enyi entanglement velocity does not depend on $n$ at first order \cite{DeBoer:2018kvc,Cotler:2016acd}. In interacting integrable models the capacity after a global quench is the second cumulant of the currents of conserved charges \cite{Travaglino:2026jtf}, and its dynamics in chaotic and free-fermion systems was studied in \cite{Aditya:2026qna}. For holographic plasmas in $d>2$ we have found that it decreases with $n$, so that the R\'enyi entropies with $n>1$ grow more slowly than the thermal R\'enyi density alone would suggest. The capacity of entanglement has been studied in two-dimensional models of gravity, where it probes the transitions between replica saddles \cite{Kawabata:2021hac,Kawabata:2021vyo} and the structure of island saddles \cite{Yu:2025tid,Arias:2026nps}, and a time-dependent capacity with the backreaction of the replicas was obtained in \cite{Arias:2026zgz}. To our knowledge the present work is the first computation of a time-dependent capacity of entanglement in an interacting theory in $d>2$.

Most of the growth of the capacity comes from the sound term, which is a statement about the long-wavelength energy fluctuations of the plasma. The area density of the surface follows the local entropy density, and the sound waves which cross the surface carry fluctuations whose weight survives the limit of long wavelengths. This makes the effect universal, in the sense that it is fixed by the equation of state, and it makes the result depend on the state through its long-wavelength structure factors alone. It also makes the R\'enyi entropy at first order a non-local functional of the membrane, in which the speed of sound appears as a new scale. For the entanglement entropy the membrane is controlled by the entanglement and butterfly velocities, while the speed of sound plays no role.

Several questions are left open.
\begin{itemize}
\item The slope $a$ does not determine the second R\'enyi entropy. The problem at finite $n$ requires the backreacted real-time geometry of \cite{Dong:2016hjy,Colin-Ellerin:2020mva} and, for the hydrodynamic part, the large-deviation functional of the plasma.
\item We have evaluated the sound term only for planar membranes. Regions of general shape require the bilocal functional of a curved membrane, including membranes whose velocity crosses the speed of sound.
\item The zero-frequency part $R_0$, which depends on the dynamics of the metric perturbations at the thermal scale, is known only numerically. A large-$d$ expansion of the static problem may give it analytically.
\item Branes with tension model quenches from boundary states with $\beta_0T\neq1$. They rescale the sound term by $1/(\beta_0T)$ and leave the zero-frequency part unchanged, but the boundary conditions which they impose on the metric fluctuations remain to be worked out.
\item It would be interesting to test the dependence of the slope on the state, and the role of the speed of sound in the saturation of a strip, in models where R\'enyi entropies can be computed at finite $n$, such as an extension of the Brownian SYK chain of \cite{Mezei:2025fcd} with a conserved energy.
\end{itemize}

\acknowledgments

JV is supported by the Deutsche Forschungsgemeinschaft (DFG) under Grant No 406116891 within the Research Training Group RTG 2522/1.

\paragraph{Use of AI tools.} The calculations of this paper were carried out in Mathematica by the AI model Claude (Anthropic), through the Wolfbook VS Code extension (\url{https://github.com/vanbaalon/wolfbook}) developed by N.~Gromov, and they were checked independently by the author. The author takes full responsibility for the content of this paper.

\paragraph{Data availability.} The Mathematica notebook \texttt{Calculations.nb}, which checks the analytical results and produces all numerical results and figures of this paper, is available as an ancillary file of the arXiv version of this paper.


\appendix
\section{Gauge transformations of the area density}
\label{app:Gauge}

In this appendix we describe how the area density of a surface changes under a diffeomorphism, which is the origin of the gauge invariance used in \cref{sec:Slab}. Let $\Sigma$ be a codimension-two surface with tangent vectors $e_a$, induced metric $\gamma_{ab}=g(e_a,e_b)$ and area density $\Phi=\frac12\gamma^{ab}h(e_a,e_b)$. Under $h\to h+\mathcal L_\xi g$ the first variation of the area gives
\begin{equation}\label{eq:FirstVariation}
\delta_\xi\Phi=D_a\xi^a_\parallel+K\cdot\xi_\perp\,,\qquad \xi^a_\parallel=\gamma^{ab}\,g(e_b,\xi)\,,
\end{equation}
where $D_a$ is the covariant derivative on $\Sigma$ and $K$ is the trace of the extrinsic curvature. On an extremal surface $K=0$, and a diffeomorphism changes the area density only by a divergence along the surface.

We have verified \cref{eq:FirstVariation} directly on the slabs of \cref{sec:Slab} for $d=3,\dots,7$, for diffeomorphisms $\xi=(\xi^v,\xi^r,\xi^x,\xi^{y_1})(r)\,e^{-i\omega v+ikx+ik_yy_1}$ with independent $(\omega,k,k_y)$. For a slab of velocity $\nu$ at a radius $r$ the difference $\delta_\xi\Phi-D_a\xi^a_\parallel$ is
\begin{equation}\label{eq:GaugeResidual}
c_d(r,\nu)\,\xi^r\,,\qquad c_d(r,\nu)=\frac{2(d-1)\,r^d(\nu^2-1)+d-2}{2r\,\big(r^d(\nu^2-1)+1\big)}\,,
\end{equation}
which does not depend on the momenta. The coefficient $c_d=\partial_r\log\big(r^{d-1}\sqrt{\nu^2-f}\big)$ is the derivative of the logarithm of the area density of the slab, i.e., the mean-curvature term of \cref{eq:FirstVariation}, and it vanishes at the extremal radius \eqref{eq:SlabRadius}. The phase of $\xi$ is constant along the slab when $\omega=\nu k$ and $k_y=0$. The divergence $D_a\xi^a_\parallel$ then integrates to zero over the slab, and $\Phi_\nu$ is gauge invariant. At $\nu=0$ this is the statement for the critical portion at zero frequency.

For a surface which reaches the boundary the divergence integrates to a flux through the anchor of the surface,
\begin{equation}\label{eq:AnchorFlux}
\int_\Sigma d^{d-1}\sigma\sqrt\gamma\,D_a\xi^a_\parallel=\oint_{\partial\Sigma}\xi_\parallel\cdot\hat n\,,
\end{equation}
where $\hat n$ is the outward normal of $\partial\Sigma$ in $\Sigma$. This flux is the shift of the cutoff surface which appears in \cref{app:Legs}. The gauge invariance of the area of an extremal surface at linear order, and its subtleties for surfaces anchored at the boundary, are discussed in \cite{Colin-Ellerin:2025dgq}. For a surface which reaches the boundary we expect the anchor flux \eqref{eq:AnchorFlux} to account for the gauge-dependent terms found in appendix A of \cite{Nakaguchi:2016zqi}. In our computation it appears as the cutoff shift of \cref{app:Legs} and as the time shift of \cref{sec:SoundTerm}, and since it lives on the legs and the anchor, which do not grow in time, it does not affect the growth rate.

\section{The coupling from the boosted black brane}
\label{app:BoostedBrane}

In this appendix we derive the coupling \eqref{eq:LambdaCoupling} from the fluid/gravity correspondence \cite{Bhattacharyya:2008mz}. Since the sound term is the largest part of $R$, and for $d\geq4$ it alone fixes the sign of the slope, we give the derivation in full. It is independent of the gradient expansion of the master field used in \cref{sec:SoundTerm}.

At zeroth order in gradients the bulk dual of a fluid with velocity $u^\mu$ and temperature $T=d/(4\pi b)$ is locally the boosted black brane
\begin{equation}\label{eq:BoostedBrane}
ds^2=-2u_\mu dx^\mu dr-r^2\big(1-(br)^{-d}\big)u_\mu u_\nu dx^\mu dx^\nu+r^2P_{\mu\nu}dx^\mu dx^\nu\,,\qquad P_{\mu\nu}=\eta_{\mu\nu}+u_\mu u_\nu\,.
\end{equation}
For $b=1$ and $u_\mu=(-1,\vec 0)$ it is the black brane \eqref{eq:Metric}. The lines of constant $(v,\vec x)$ are ingoing null rays, $g_{rr}=0$ and $g_{yy}=r^2$, so that the metric is written in the gauge in which \cref{eq:LambdaCoupling} is defined.

A sound wave perturbs the temperature and the velocity of the fluid. At linear order we write $b=1-\delta$ and $u_\mu=(-1,\beta_x,\vec 0)$. Since $\varepsilon=(d-1)\,b^{-d}$ in our units, the energy density changes by $\delta\varepsilon=d(d-1)\,\delta$. Energy conservation, $\partial_v\delta\varepsilon+\partial_x\big[(\varepsilon+P)\beta_x\big]=0$ with $\varepsilon+P=d$, then gives $\beta_x=\vph\,\delta\varepsilon/d$ for a plane wave with phase velocity $\vph=\omega/k$.

The slab of velocity $\nu$ is the surface $x=\nu v$ at the radius $\rnu$ of \cref{eq:SlabRadius}, with tangent vectors $e=\partial_v+\nu\,\partial_x$ and $\partial_{\vec y}$. The background gives $g(e,e)=r^2(\nu^2-f)$, while the perturbation of \cref{eq:BoostedBrane} gives
\begin{equation}
h(e,e)=r^{2-d}\big(d\,\delta-2\nu\,\beta_x\big)\,,\qquad h_{yy}=0\,.
\end{equation}
The area density \eqref{eq:AreaDensity} of the slab is therefore
\begin{equation}
\Phi_\nu=\frac{h(e,e)}{2\,g(e,e)}\bigg|_{r=\rnu}=\frac{d\,\delta-2\nu\,\beta_x}{2\big[1-(1-\nu^2)\rnu^d\big]}=\frac{d-1}d\,\big(d\,\delta-2\nu\,\beta_x\big)\,,
\end{equation}
where in the last step we used $(1-\nu^2)\rnu^d=\frac{d-2}{2(d-1)}$. Inserting $\delta$ and $\beta_x$ we find
\begin{equation}
\Phi_\nu=\frac{d-2(d-1)\,\nu\,\vph}{d^2}\;\delta\varepsilon\,,
\end{equation}
which is \cref{eq:LambdaCoupling} with $\delta\varepsilon=\frac{k^2}{d-1}\PoZ$ of \cref{eq:Dictionary}.

The two terms of the coupling have a simple origin. The first comes from the change of the temperature. On the critical portion, $\nu=0$, it is the only one, and it gives $\cpl=1/d=d\ln s/d\varepsilon$, since $s\propto\varepsilon^{(d-1)/d}$. The second comes from the velocity of the fluid relative to the slab, and it vanishes when the slab is at rest. At the butterfly velocity the coupling on the line of the slab, $\cpl(v_B,v_B)$, vanishes, in agreement with the vanishing of the area density on the horizon (\cref{sec:Slab}). The coupling to sound at the butterfly velocity, $\cpl(v_B,\pm c_s)$, does not vanish, e.g., it is $(3\mp\sqrt6)/9$ for $d=3$, since the sound cone and the line $\omega=v_Bk$ are different lines in the $(\omega,k)$ plane. We have also checked that the metric of the master field, transformed to this gauge, agrees with the linearized metric \eqref{eq:BoostedBrane} on the sound cone for $d=3,\dots,10$.

\section{The interior two-point function: comparison and an exact test}
\label{app:Rule}

In this appendix we compare the interior two-point function \eqref{eq:InteriorRule} with the Hartle--Hawking function of \cite{Lanir:2017oia}, and we test it against an exact propagator at nonzero frequency.

\paragraph{Comparison with \cite{Lanir:2017oia}.} For a scalar field on an asymptotically flat black hole, the Hartle--Hawking Hadamard function between two interior points was obtained in \cite{Lanir:2017oia} in two steps. The function of the Unruh state is built from its Bogoliubov coefficients on the past and left horizons, and the difference between the Hartle--Hawking and Unruh functions involves only modes which are regular at the future horizon, so that it continues into the interior directly. The result is an integral over $\omega>0$ and a sum over angular momenta of
\begin{equation}\label{eq:LLOS}
\coth\frac{\beta\omega}2\Big(\{f^L,f^{L*}\}+\{f^R,f^{R*}\}\Big)+\frac{2}{\sinh\frac{\beta\omega}2}\,\mathrm{Re}\Big(\rho^{\rm up}\{f^R,f^{L*}_{(-\omega)}\}\Big)\,,
\end{equation}
where $\{A,B\}\equiv A(x)B(x')+A(x')B(x)$. The functions $f^{L}$ and $f^{R}$ are the interior modes defined by the data $e^{-i\omega u}$ on the left event horizon and $e^{-i\omega v}$ on the right event horizon, respectively, each vanishing on the other horizon, and $\rho^{\rm up}$ is the reflection coefficient of the modes which come out of the past horizon. In \cite{Lanir:2017oia} the transmission coefficient of these modes cancels from \cref{eq:LLOS} because $|\rho^{\rm up}|^2+|\tau^{\rm up}|^2=1$. In AdS the boundary reflects these modes completely, so that $\tau^{\rm up}=0$ and $|\rho^{\rm up}|=1$, and the only datum of the state left in \cref{eq:LLOS} is the phase of $\rho^{\rm up}$.

To compare with \cref{eq:InteriorRule}, let $\tilde\psi\equiv e^{-i\omega r_*}\Zin$. The dictionary is $f^R=\tilde\psi\,e^{-i\omega t}$, $f^L=\tilde\psi^*e^{-i\omega t}$ and $f^{L*}_{(-\omega)}(x')=\tilde\psi(r')\,e^{i\omega t'}$, with $t=v-r_*$, so that $f^R$ is the ingoing mode $\Zin$ and $f^L$ the outgoing mode $\Zout$ inside the horizon. Summing \cref{eq:InteriorRule} over $\pm\omega$ and over the two orderings of the points, and multiplying by $2\omega\Nh$, we find \cref{eq:LLOS} identically, for general radii, with $\rho^{\rm up}$ replaced by the phase $c/c^*$. The factor $1/(2\omega\Nh)$, the inverse flux of $\Zin$ into the horizon, plays the role of the Klein--Gordon normalization of the modes of \cite{Lanir:2017oia}. Since the derivation of \cite{Lanir:2017oia} goes through the Unruh state rather than through the continuation of \cref{sec:Continuation}, the agreement is a consistency check of the latter.

\paragraph{A test at nonzero frequency.} We test \cref{eq:InteriorRule} against an exact propagator in AdS$_5$-Rindler,
\begin{equation}\label{eq:Rindler}
ds^2=-f\,dt^2+\frac{dr^2}{f}+r^2dH_3^2\,,\qquad f=r^2-1\,,\qquad T=\frac1{2\pi}\,,
\end{equation}
a hyperbolic black hole whose Hartle--Hawking state is the vacuum of global AdS$_5$. For a conformally coupled scalar, with $m^2=-15/4$ and $\Delta=5/2$, the vacuum Wightman function is
\begin{equation}\label{eq:RindlerPropagator}
G(\chi)=\frac{1}{16\sqrt2\,\pi^2}\Big[(\chi-1)^{-3/2}-(\chi+1)^{-3/2}\Big]\,,
\end{equation}
where $\chi$ is minus the inner product of the two points in the embedding space. For two interior points at the same radius $r_0<1$, $\chi=(1-r_0^2)\cosh\Delta t+r_0^2\cosh\rho$, where $\rho$ is the geodesic distance on $H_3$. The exact two-point function of the modes is
\begin{equation}\label{eq:RindlerExact}
W_{\rm ex}(\omega,\lambda;r_0)=\int d\Delta t\;e^{i\omega\Delta t}\int_0^\infty4\pi\sinh^2\!\rho\,d\rho\;\frac{\sin\lambda\rho}{\lambda\sinh\rho}\;G(\chi)\,,
\end{equation}
where $-(\lambda^2+1)$ is the eigenvalue of the Laplacian on $H_3$.

The radial modes are hypergeometric functions, and the flux of the ingoing mode into the horizon, which replaces $2\omega\Nh$ in \cref{eq:InteriorRule}, is $2\omega$, so that the comparison involves no fitted parameter. At three values of $(\lambda,r_0)$ and for $\beta\omega$ between $6\times10^{-4}$ and $2\pi$, of both signs, \cref{eq:InteriorRule} and the exact function agree to $2.3\times10^{-11}$, which is the precision of the numerical integration in \cref{eq:RindlerExact}. A selection of the values is given in \cref{tab:Rindler}.

\begin{table}[t]
\centering
\begin{tabular}{ccccc}
\hline
$\beta\omega$ & $(\lambda,r_0)$ & exact & \cref{eq:InteriorRule} & relative difference\\
\hline
$6\times10^{-4}$ & $(1,1/2)$ & $2.423970225349$ & $2.423970225397$ & $2.0\times10^{-11}$\\
$2$ & $(1,1/2)$ & $2.395280514875$ & $2.395280514851$ & $-1.0\times10^{-11}$\\
$6$ & $(2/5,4/5)$ & $0.994194061388$ & $0.994194061387$ & $-7.9\times10^{-13}$\\
$\pm2\pi$ & $(2/5,4/5)$ & $0.955761586371$ & $0.955761586369$ & $-2.4\times10^{-12}$\\
$2$ & $(23/10,3/10)$ & $2.527321329176$ & $2.527321329234$ & $2.3\times10^{-11}$\\
\hline
\end{tabular}
\caption{The Hartle--Hawking two-point function of a conformally coupled scalar in AdS$_5$-Rindler at two interior points with the same radius $r_0$, for the mode with frequency $\omega$ and eigenvalue $-(\lambda^2+1)$ on $H_3$. The exact function \eqref{eq:RindlerExact} is compared with \cref{eq:InteriorRule}.}
\label{tab:Rindler}
\end{table}

\section{The legs of the extremal surface}
\label{app:Legs}

The extremal surface consists of the critical portion and of two legs, which connect it to the boundary and cross the future horizon. For the entanglement entropy the legs contribute a term which does not grow with time and a shift of the time of order $\beta$, since their shape does not depend on $t$ \cite{Mezei:2016zxg}. In this appendix we show that the same holds for the variance of the area, so that the legs add a constant to it and do not change its growth rate. For the variance the argument requires one more ingredient. The legs are fixed in shape and only translated as the critical portion grows, and their contribution to the variance is therefore bounded in time provided their correlation with the critical portion, summed over momenta, is finite. We verify this condition for the static modes in $d=3,4,5$, which enter the zero-frequency part, for the modes at nonzero frequency in $d=3$, and for the sound modes, which enter the sound term, in every $d$.

\paragraph{The leg.} At $x=0$ the leg is a curve $v(r)$ with area density $r\sqrt{-r^2f\,v'^2+2v'}$ per unit $y$ and unit $r$. Since $v$ is a cyclic variable its conjugate momentum $p$ is conserved, and the late-time leg has $p=v_E$. The solution which is regular at the future horizon is
\begin{equation}\label{eq:Leg}
v'(r)=\frac{r^4f+p^2-\sqrt{p^2(p^2+r^4f)}}{r^2f\,(r^4f+p^2)}\,.
\end{equation}
It is finite at the horizon, and it diverges as $1/(r-\rc)$ at the critical surface, so that the leg approaches the critical portion logarithmically in $v$. The metric perturbation \eqref{eq:Debye} built from the ingoing solution $\Zin$ is also finite at the horizon, for general $(\omega,k)$.

\begin{figure}[t]
\centering
\includegraphics{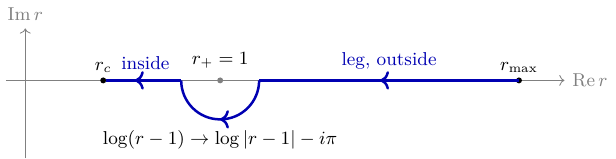}
\caption{The contour of the leg integral in the complex $r$ plane, from the cutoff $r_{\rm max}$ to the junction with the critical portion at $\rc$. Passing below the horizon implements the Hartle--Hawking continuation of the logarithmic static solution.}
\label{fig:Contour}
\end{figure}

\paragraph{The leg integral.} We integrate the area density of the source-free static solution along the leg. The solution is continued through the horizon with the Hartle--Hawking prescription $\log(r-1)\to\log|r-1|-i\pi$, on a contour in the complex $r$ plane which passes below $r=1$ (\cref{fig:Contour}). We subtract the portion which runs along the critical surface,
\begin{equation}\label{eq:LegIntegral}
\ell_{\rm leg}=\int_{\rm leg}\Phi-p\,\Phi_c\int_{\rm leg}dv\,,
\end{equation}
and we consider the ratio of the correlation between a leg and the critical portion to that of the critical portion with itself,
\begin{equation}\label{eq:LegRatio}
\varrho=\frac{\mathrm{Re}\big(\ell_{\rm leg}\,(p\,\Phi_c)^*\big)}{|p\,\Phi_c|^2}\,.
\end{equation}
This ratio does not depend on the contour to ten digits, and it converges both at the boundary and at the junction with the critical portion.

\paragraph{The cutoff shift.} In the Debye gauge $\varrho\simeq-1.39/k^2$ as $k\to0$ for $d=3$, and similarly $\varrho\simeq-1.35/k^2$ and $-1.28/k^2$ for $d=4,5$, so that the sum over modes of the correlation between the legs and the critical portion would diverge. This behavior, however, is an artifact of the gauge. The Debye-gauge metric of the source-free solution is not in the radial gauge with normalizable fall-off.

The diffeomorphism which brings it to that gauge has the leading term $\xi^r=-r^{3-d}/[2(d-1)(d-2)]$ per unit normalization of $\MZ$. In $d=3$ this is a constant radial shift, $\xi^r=-\frac14$. It moves the cutoff surface, which has to be displaced so that the metric induced on it is unchanged \cite{Chang:2013mca,Colin-Ellerin:2025dgq}. By \cref{eq:AnchorFlux} the diffeomorphism changes the leg integral only by the flux through the anchor, which equals $-1/[2(d-1)(d-2)]$ and does not depend on $k$. With the area measured at the physical cutoff the ratio is finite. Extrapolating our values at large radial cutoff $R$, which approach their limit as $1/R$, we find $\varrho\to-0.937$, $-0.834$ and $-0.776$ as $k\to0$ for $d=3,4,5$, and $\varrho\approx-1.91$, $-1.56$ and $-1.39$ at $k=12$. The correlation between the legs and the critical portion, $\varrho\,N(0,k,0)$, is therefore integrable in $k$, since $N(0,k,0)$ is finite as $k\to0$ and falls as $k^{-3}$.

\paragraph{The growth rate.} The terms of the variance which grow with time come from the critical portion, whose length grows linearly. The correlations between the legs and the critical portion are bounded in time, since the legs are fixed in shape and only translated, and their kernel is integrable. The legs therefore add a constant to the variance and leave the growth rate unchanged.

At nonzero $\omega$ the source-free solution is a combination of $\Zin$ and of the outgoing solution, which we continue through the horizon on the same contour, and the integrand acquires the phase $e^{-i\omega v}$ of the mode along the leg. We have computed the leg integral in this way for $d=3$, at $\omega$ and $k$ between $\frac12$ and $4$. The ratio $\varrho$ is finite, it approaches its static value linearly in $\omega$, and at large $\omega$ it falls as $-i/\omega$. The leg integrals are therefore regular as $\omega\to0$, as expected from the Kruskal prescription at the crossing of the horizon, whose limit $\omega\to0$ is the contour used here. The argument relies on the reflection symmetry of the configuration, and it does not cover asymmetric configurations, such as unequal times on the two sides.

\paragraph{The sound modes.} For the sound modes the split of the growth between the critical portion and the legs depends on the gauge. As we have seen in \cref{sec:SoundTerm}, the area density of the critical portion changes by a total derivative under the diffeomorphism which relates the Debye gauge to the gauge of the ingoing null rays, and a total derivative ends on the legs. The statement that the legs add a constant refers to the latter gauge, in which the growth of the capacity is governed by \cref{eq:LambdaCoupling}.

In that gauge a long-wavelength sound wave changes the metric along a leg only through the local temperature, $\delta g_{vv}=r^{2-d}\,\delta\varepsilon/(d-1)$, since the leg has no tangent along $x$. In general $d$ the leg has the area density $r^{d-2}\sqrt{2v'-r^2f\,v'^2}$ per unit $r$ and unit volume in $\vec y$, and the conserved momentum $p=v_E$. We define its coupling to the sound mode by
\begin{equation}\label{eq:LambdaLeg}
\cpl_{\rm leg}\,\delta\varepsilon=\int_{\rm leg}\Phi-p\,\cpl\,\delta\varepsilon\int_{\rm leg}dv\,,\qquad \cpl=\frac1d\,,
\end{equation}
where the second term subtracts the portion which runs along the critical surface. The integral is taken on the real $r$ axis, since in this gauge the perturbation is regular at the horizon. It converges at the boundary and at the junction, and we find
\begin{equation}\label{eq:LambdaLegValues}
\cpl_{\rm leg}\approx-0.140898\,,\quad-0.086639\,,\quad-0.062917\,,\quad-0.049559\,,\quad-0.040967\quad(d=3,\dots,7)\,.
\end{equation}
If the subtraction is done with the Debye value $(d-2)/d^2$ of \cref{eq:LambdaDebye} instead of $\cpl$, the integral diverges logarithmically at the junction. As a check, the scaling symmetry of the black brane relates $\cpl_{\rm leg}$ to the area of the unperturbed leg, and the two computations agree. Since the renormalized area of the unperturbed leg is finite in every $d$, the same relation shows that $\cpl_{\rm leg}$ is finite in every $d$. Finally, keeping the phase $e^{-i\omega v}$ of the mode along the leg, the coupling approaches \cref{eq:LambdaLegValues} linearly in $\omega$. The coupling of the legs to the sound modes is therefore finite as $\omega\to0$, the correlation between the legs and the critical portion is bounded in time, and the legs add a constant to the variance. A term of order $1/\omega$, which is what the time shift of the Debye gauge would give, would instead have contributed to the growth rate.

\section{Locality of the zero-frequency part}
\label{app:Locality}

In this appendix we determine the distance over which the zero-frequency parts of two pieces of the membrane are correlated. The correlation between two parallel slabs at distance $D$ is the cosine transform of the two-point function $N_\nu(k)$ of \cref{eq:RNu}. Its decay is set by the singularity of $N_\nu$ closest to the real $k$ axis. On the line $\omega=\nu k$ this singularity is a quasinormal mode of \cref{eq:KIEquation}, a zero of the Wronskian of $\Zin$ and $\ZN$. For $d=3,4$ and velocities on both sides of $c_s$ it lies on the imaginary axis, at $k_*=\mp i/\ell$ for $\nu\lessgtr c_s$, so that the correlations decay as $e^{-D/\ell}$ without oscillations. Locating this zero of the Wronskian numerically on the imaginary $k$ axis, we find $\beta/\ell\approx5.859$, $3.607$ and $3.106$ for $d=3$ at $\nu=0.3$, $0.5$ and $0.8$, and $\beta/\ell\approx2.752$, $0.441$ and $4.520$ for $d=4$ at $\nu=0.4$, $0.6$ and $0.75$.

In each of these cases we have verified with the argument principle that the Wronskian has no other zeros with $|{\rm Im}\,k|<1/\ell$ and $0.1\leq{\rm Re}\,k\leq6$. At smaller $|k|$ we are in the hydrodynamic regime, where the only singularities are the sound poles. For imaginary $k$ the function $\Lk$ has a zero on the real $r$ axis, which is an apparent singularity of \cref{eq:KIEquation}, and we integrate the radial equation on a complex contour.

Near the speed of sound this mode becomes the sound pole of hydrodynamics, $\nu k=c_sk-\frac i2\ns k^2$, so that
\begin{equation}\label{eq:CorrelationLength}
\ell(\nu)\simeq\frac{\ns}{2\,|c_s-\nu|}\,.
\end{equation}
We have verified this behavior for $d=3,4,6$. For $d=3$ the ratio $2(c_s-\nu)/(i\,k_*\ns)$ is $1.0018$ and $0.9982$ at $\nu/c_s-1=\mp10^{-3}$, with deviations from one which are linear in $\nu-c_s$. The correlation length therefore diverges at the speed of sound. Since a configuration of two slabs requires $D$ to be larger than the extent of the membrane, the zero-frequency part is non-local only in a window $|\nu-c_s|\lesssim\ns/t$, where $t$ is the duration of the process.

\section{Numerical methods}
\label{app:Numerics}

Three quantities of this paper have no closed form, and we evaluate them numerically. The first is the zero-frequency part, $R_0$ for the critical portion and $R_0(\nu)$ for the slabs. The second is the sound term evaluated in full gravity, without the gradient expansion, which we use for $d=3$ as a test of \cref{eq:DeltaR}, together with the height of the sound peak. The third consists of the two sound terms of the strip at finite width, the cross term of its edges and the covariance of its two copies. The first two are integrals over the momentum $k$ of two-point functions built from solutions of the radial equation \eqref{eq:KIEquation}, while the third requires only the hydrodynamic correlator. For each of them we state what is evaluated, which feature of the integrand determines the method, and how accurate the result is. We begin with the solutions of the radial equation, which are common to the first two.

\subsection{Solutions of the radial equation}

The two-point function \eqref{eq:InteriorRule} requires, at given $(\omega,k)$, the ingoing solution $\Zin$, the outgoing solution $\Zout$, and the coefficient $c$ of the decomposition \eqref{eq:ZNDecomposition} of the source-free solution $\ZN$. Each of these objects is simple at one end of the radial interval. The ingoing solution is analytic at the horizon, and we construct it as a Frobenius series there. We then continue it by numerical integration of \cref{eq:KIEquation}, outward to a large radius and inward to the radius of the surface, $\rc$ or $\rnu$, or we use the series itself when this radius lies within its disc of convergence. The outgoing solution follows from \cref{eq:ZoutDef}, with the tortoise coordinate written as $\frac1d\log|r-1|$ plus a function which is analytic at the horizon. The source-free solution is given at large $r$ by its asymptotic series, and its decomposition into $\Zin$ and $\Zout$, i.e., the coefficient $c$, follows from Wronskians at a large radius. At $\omega=0$ the same construction gives the static solutions $g_0$ and $g_1$ of \cref{eq:g1Def}, and the Wronskians with the source-free solution give the coefficients $\lambda_0$ and $\lambda_1$ of $\psi_s$.

At nonzero frequency one more point requires care. On the line $\omega=\nu k$ the modes are evanescent outside the horizon at large $k$, so that they vary exponentially between the horizon and the boundary, and the conserved current \eqref{eq:Flux} evaluated at large radius is a difference of exponentially large terms. We therefore take the flux of $\Zin$ into the horizon from its exact value at the horizon, $2i\omega\Nh$ (\cref{sec:Exterior}), and we integrate the radial equation with a working precision of $50$ digits. At $\omega=0$ this problem does not arise, and $24$ digits suffice.

\subsection{The zero-frequency part}

For the critical portion we evaluate the integral \eqref{eq:R0} of the static two-point function \eqref{eq:NStatic}. At each $k$ its integrand requires the static solutions and their area densities at $\rc$, which we obtain as above. The integrand is smooth, it is finite as $k\to0$, and it decays as $k^{-3}$, so that most of the weight comes from momenta of the order of the temperature. We compute the integral with Gauss--Legendre quadrature on dyadic segments up to $k=64$, and we fit the integrand at the largest momenta to $c_3/k^3+c_5/k^5$, which we integrate analytically beyond $k=64$. Increasing the order of the quadrature and adding a term $c_7/k^7$ to the fit changes $R_0$ by about $10^{-8}$, well below the digits quoted in \cref{tab:R}.

For a slab of velocity $\nu$ we evaluate \cref{eq:RNu} in the same way, with $N_\nu(k)$ given by \cref{eq:InteriorRule} at $r_1=r_2=\rnu$, the area density \eqref{eq:PhiAlphaBeta}, and the modes on the line $\omega=\nu k$. The results at a sample of velocities are given in \cref{tab:RNu}. As $\nu$ approaches the speed of sound, $N_\nu(k)$ develops at small $k$ the sound peak of \cref{sec:SoundTerm}, whose height grows as $(\nu^2-c_s^2)^{-2}$, and the expansion in $n-1$ ceases to be uniform (\cref{fig:Tension}). The data of \cref{fig:Tension} are therefore obtained on a grid of velocities which stays at least $0.03$ away from the speed of sound.

\begin{table}[t]
\centering
\begin{tabular}{cccc@{\hspace{2.5em}}cccc}
\hline
$d$ & $\nu$ & $R_0(\nu)$ & $a(\nu)$ & $d$ & $\nu$ & $R_0(\nu)$ & $a(\nu)$\\
\hline
3 & 0.3 & 1.1246265 & $-0.5738791$ & 6 & 0.2 & 6.2881703 & $-4.2376132$\\
3 & 0.6 & 1.5880232 & $-1.1403372$ & 6 & 0.6 & 1.3079783 & $-1.4653433$\\
3 & 0.75 & 1.1519634 & $-1.1537902$ & 7 & 0.2 & 8.7765325 & $-6.2252348$\\
3 & 0.8 & 0.2032998 & $-0.1986134$ & 7 & 0.6 & 1.0188400 & $-1.1995188$\\
4 & 0.2 & 2.4825834 & $-1.4251939$ & 8 & 0.2 & 11.7166927 & $-8.6631224$\\
4 & 0.65 & 1.8218057 & $-1.8768066$ & 8 & 0.6 & 0.8644943 & $-1.0678773$\\
5 & 0.2 & 4.2018950 & $-2.6497229$ & 9 & 0.2 & 15.1744345 & $-11.6175773$\\
5 & 0.62 & 1.4021244 & $-1.5047694$ & 9 & 0.6 & 0.7681491 & $-0.9938162$\\
 & & & & 10 & 0.2 & 19.2350261 & $-15.1741998$\\
 & & & & 10 & 0.6 & 0.7021481 & $-0.9498019$\\
\hline
\end{tabular}
\caption{The zero-frequency part $R_0(\nu)$ of the growth rate of the capacity of a slab of velocity $\nu$, in units of its entropy, \cref{eq:RNu}, and the coefficient $a(\nu)=(d-1-R_0(\nu)-\Delta R(\nu))/2$ of the planar R\'enyi tension, \cref{eq:FirstOrderTension}, with $\Delta R(\nu)$ given by \cref{eq:DeltaRNu}.}
\label{tab:RNu}
\end{table}

\subsection{The height of the sound peak}

The test of the coupling \eqref{eq:LambdaCoupling} in \cref{sec:SoundTerm} compares the limit $k\to0$ of $N_\nu(k)$ with the height $2T\,d\,\ns\,\cpl(\nu,\nu)^2/(\nu^2-c_s^2)^2$ of the hydrodynamic peak. We make this comparison at $\nu=c_s(1\pm0.003)$, for the following reason. Away from the speed of sound the limit $k\to0$ of $N_\nu$ also receives contributions which the hydrodynamic peak does not describe. Close to it the peak, whose height grows as $(\nu^2-c_s^2)^{-2}$, dominates the limit, and the comparison isolates the coupling of the sound mode.

The hydrodynamic peak is the leading term in gradients. On the line $\omega=\nu k$ the peak $(\frac{k^2}{d-1})^2G^\MZ_{\rm sym}$ of \cref{eq:GSym} depends on $k$ only through $k^2$, and we write $N_\nu(k)=N_\nu(0)+e_1k^2+O(k^4)$, with an unknown coefficient $e_1$. We evaluate $N_\nu$ at $k_1=2^{-13}$ and $k_2=2^{-14}=k_1/2$, and we eliminate the term in $k^2$ between the two values,
\begin{equation}\label{eq:Richardson}
N_\nu(0)=\frac{4N_\nu(k_2)-N_\nu(k_1)}3+O(k_1^4)\,,
\end{equation}
which is Richardson extrapolation in $k^2$. The extrapolated and predicted heights agree to $1.7\times10^{-5}$ in $d=3$, and the difference decreases with $d$ to $2.6\times10^{-7}$ in $d=10$.

\subsection{The sound term in full gravity}
\label{app:FullGravity}

The closed form \eqref{eq:DeltaR} rests on two statements, that the area density of the critical portion is given at long wavelengths by the gradient expansion, and that outside the hydrodynamic range the difference $N(\omega,k,0)-N(0,k,0)$ vanishes as $\omega\to0$. To test both at once, we evaluate for $d=3$ the definition \eqref{eq:RSplit} of the sound term directly, with the exact modes of \cref{eq:KIEquation}. That is, we compute
\begin{equation}\label{eq:IOmega}
I(\omega)=\int\frac{dk}{2\pi}\Big[N(\omega,k,0)-N(0,k,0)\Big]
\end{equation}
at small nonzero $\omega$, and we compare its limit $\omega\to0$ with the value $(d-1)^{3/2}/4\pi$ which \cref{eq:DeltaR} predicts. The computation proceeds in three steps. We first need the area density of the critical portion at nonzero frequency, in the gauge of \cref{sec:SoundTerm}, then its two-point function, and finally the integral over $k$, whose weight is concentrated in the narrow sound peaks.

\paragraph{The area density at nonzero frequency.} At $\omega\neq0$ the area density of the critical portion depends on the gauge, \cref{eq:GaugeSlab}, and the sound term refers to the gauge of \cref{sec:SoundTerm}, in which $g_{rr}=0$ and $g_{yy}=r^2$, and $v$ is the boundary time at the boundary. We reach it from the Debye gauge with a diffeomorphism $\xi=(\xi^v,\xi^r,\xi^x)(r)\,e^{-i\omega v+ikx}$. Since $\mathcal L_\xi g$ has the components $2r\xi^r$ along $yy$ and $2\partial_r\xi^v$ along $rr$, the two conditions fix
\begin{equation}\label{eq:XiNullGauge}
\xi^r=-\frac{h_{yy}}{2r}\,,\qquad \xi^v(r)=\frac12\int_r^\infty h_{rr}(r')\,dr'\,,
\end{equation}
where the lower end of the integral is chosen so that $\xi^v\to0$ at the boundary, and $\xi^x$ does not enter the area density of the critical portion. By \cref{eq:PhiCritical} the area density in this gauge is
\begin{equation}\label{eq:PhiNullGauge}
\Phi_c=\tilde{\mathfrak a}\,\MZ(\rc)+\tilde{\mathfrak b}\,\partial_r\MZ(\rc)-i\omega\,\xi^v(\rc)\,,
\end{equation}
where $\tilde{\mathfrak a}$ and $\tilde{\mathfrak b}$ are the coefficients of the Debye gauge with the local contribution of $\xi^r$ added. At $\omega=0$ they reduce to $\mathfrak a_c$ and $\mathfrak b_c$ of \cref{eq:AlphaBetaCritical}, as they must, since there the area density is gauge invariant.

The last term of \cref{eq:PhiNullGauge} is the time shift of \cref{sec:SoundTerm}. Since $\xi^v$ is of order $\delta\varepsilon/k$, at the sound peak, $k\simeq\omega/c_s$, this term is of the same order as the Debye area density, and it turns the coupling $(d-2)/d^2$ of \cref{eq:LambdaDebye} into $\cpl=1/d$.

\paragraph{The integral across the horizon.} Since $\rc<1$, the integral which gives $\xi^v(\rc)$ runs along the ingoing null ray from the boundary through the horizon. In the Debye gauge $h_{rr}$ contains the factor $1/f$, \cref{eq:Debye}. For the ingoing solution its residue at $r=1$ vanishes, as it must for a mode which is regular on the future horizon, and we integrate along the real axis. The outgoing solution is not analytic at the horizon, and we continue its integral around $r=1$ on a small semicircle in the upper half of the $r$ plane, which is the continuation of \cref{sec:Continuation} for a point which reaches the interior from the first sheet. Relative to the branch with $\log|r-1|$ used inside the horizon in \cref{eq:InteriorRule}, the exterior branch of $\Zout$ then carries the factor $e^{\beta\omega/2}$. Beyond a large radius we integrate $h_{rr}$ analytically on the asymptotic series of the solutions.

\paragraph{The two-point function.} Let $\Phi_c[\Zin]$ and $\Phi_c[\Zout]$ be the area densities \eqref{eq:PhiNullGauge} of the two modes. Replacing each solution in \cref{eq:InteriorRule} by its area density, the Wightman function of the area density at $r_1=r_2=\rc$ is
\begin{equation}\label{eq:WPhi}
W_\Phi(\omega,k)=\frac{(1+\nB)\,|\Phi_c[\Zin]|^2+\nB\,|\Phi_c[\Zout]|^2}{2\omega\Nh}+\frac{\text{Re}\big((c/c^*)\,\Phi_c[\Zin]\,\Phi_c[\Zout]^*\big)}{2\omega\Nh\,\sinh(\beta\omega/2)}\,.
\end{equation}
In the Debye gauge this function is even in $\omega$. In the gauge of the null rays it is not, and the symmetrized function of \cref{eq:NDef} is $N(\omega,k,0)=\frac12[W_\Phi(\omega,k)+W_\Phi(-\omega,k)]$. At fixed $k$ each Wightman function differs from $N(0,k,0)$ at first order in $\omega$, with opposite signs, while $N(\omega,k,0)-N(0,k,0)$ is of order $\omega^2$, as we have verified at $k=1$.

\paragraph{The integral over $k$.} At small $\omega$ the integrand of \cref{eq:IOmega} has three regions. Near $k_p=\omega/c_s$ it has the sound peak of \cref{eq:GSym}, of width $\gamma=\ns\,\omega^2/(2c_s^3)$, which carries almost all of its weight. At $k\ll\omega$ it tends to a finite value. Away from the peak it is of order $\omega^2$, as we have just seen. The peak is very narrow, $\gamma\approx1.2\times10^{-3}$ at $\omega=1/20$, and on $[k_p/2,2k_p]$ we use the variable $\theta$ defined by $k=k_p+\gamma\tan\theta$, in which the peak is a smooth function. The rest of the range up to $k=8$ is divided into dyadic segments, and every segment is integrated with Gauss--Legendre quadrature. We omit the range $k>8$, whose contribution is of order $\omega^2$ and does not survive the limit $\omega\to0$.

\paragraph{The result.} In units of the prediction $(d-1)^{3/2}/4\pi$, the integral \eqref{eq:IOmega} is $0.99462$, $0.99851$ and $0.99950$ at $\omega=1/20$, $1/40$ and $1/80$. The successive differences decrease by a factor $3.97$, as expected for corrections of order $\omega^2$, and the quadratic through the three values extrapolates to $0.99984$ at $\omega=0$. The region of the peak alone gives $0.983$ and $0.992$ of the prediction at $\omega=1/20$ and $1/40$, so that the sound term is indeed the weight of the sound peaks. At the peak itself, the two-point function agrees with the hydrodynamic peak of \cref{eq:GSym} with the coupling $\cpl=1/d$ of \cref{eq:LambdaCoupling} to $8\times10^{-4}$, $2\times10^{-4}$ and $5\times10^{-5}$ at the same three frequencies.

The same computation without the term in $\xi^v$, i.e., in the Debye gauge, gives instead the peak with the coupling $(d-2)/d^2$ of \cref{eq:LambdaDebye}. In that gauge the integrand contains in addition a term proportional to $\omega^4/k^4$ at $k\ll\omega$, which is pure gauge and whose integral over $k$ diverges. The full gravitational computation therefore confirms both the value \eqref{eq:DeltaR} and the role of the gauge. The sound term is finite, and equal to \cref{eq:DeltaR}, when the area is counted per unit boundary time.

\subsection{The strip at finite width}

For the strip of \cref{sec:Strip} we evaluate the two sound terms of \cref{eq:StripSaturationX} with the correlator \eqref{eq:GeeTime}. The first is the cross term $X(L_f,\ell_A)=\int_0^{L_f}dL\,\partial_LX$ at $L_f=2t_s$, with $\partial_LX$ given by \cref{eq:CrossRate}. Integrating over $L$ first, the cross term is $\frac{2c_s^3}{T(\varepsilon+P)}\int\frac{dk}{2\pi}\cos(k\ell_A)\int_0^{L_f}du\,(L_f-u)\,G_{\varepsilon\varepsilon}(u,k)$, and we do the integral over $u$ in closed form before the one over $k$. The second is the covariance $Y(t_s,\ell_A)$ of the two copies, \cref{eq:CovLR}, which requires a single integral over $k$. By \cref{eq:StripSaturationX} the sound part of the slope of $t_s^{(n)}/t_s$ is $\Delta R\,X(2t_s,\ell_A)/4t_s-(d-1)\,Y(t_s,\ell_A)/2\ell_A$. In the scaling limit it equals $\frac{\Delta R}2(1-v_E/c_s)\approx0.0271$ for $d=3$, where only the first term contributes, and $-\frac{d-1}2(1-c_s/v_E)\approx-0.104$ for $d=4$, where only the second does.

The integral over $k$ needs a regulator. The equal-time correlator of linear hydrodynamics does not depend on $k$, and for $k>c_s/\Gamma$ the hydrodynamic mode is overdamped, so that the integrand does not decay at large $k$. Since hydrodynamics applies only for $k\ll T$, the physical result is the part which does not depend on how the large momenta are cut off. A sharp cutoff $k<k_c$ leaves oscillations of order $\sin(k_c\ell_A)$, and we use instead the smooth regulator $e^{-k^2/k_c^2}$. With it the cross term changes by less than $0.3\%$ between $k_c=4$ and $k_c=8$ at $\ell_A/\beta=9.5$, and by less than $0.2\%$ between $k_c=2$ and $k_c=4$ at the larger widths. The sound part of the slope, which includes the covariance $Y$, changes by less than $0.2\%$ between $k_c=2$ and $k_c=8$ for $d=3$, and by less than $0.05\%$ between $k_c=2$ and $k_c=4$ for $d=4$, at the widths quoted below. The rate shown in \cref{fig:StripFront} changes by less than $10^{-3}$ when $k_c$ is doubled.

For $d=3$ the contribution of the cross term to the slope is $0.047$, $0.034$ and $0.028$ at $\ell_A/\beta=9.5$, $38$ and $153$. It is larger than in the scaling limit since the front of the cross term, of width $\sqrt{\ns\,\ell_A/c_s^3}$, starts before $L=\ell_A/c_s$. The contribution of the covariance of the two copies is $-0.033$, $-0.011$ and $-0.002$ at the same widths, since the covariance has a tail of the same width after $t_*$. The sound part of the slope is therefore $0.014$, $0.023$ and $0.026$. At $\ell_A/\beta=611$, $2445$ and $9778$ the same integrals give $0.0269$, $0.02707$ and $0.02712$, and the difference from the scaling value $0.02714$ decreases as $\beta/\ell_A$. For $d=4$ the sound part of the slope is $-0.122$, $-0.108$ and $-0.105$ at $\ell_A/\beta=9.5$, $38$ and $153$, of which the cross term contributes $0.032$, $0.008$ and $0.0004$.

To include the gravitational dispersion of the sound mode, as described in \cref{sec:Strip}, we compute the frequency of the sound quasinormal mode of \cref{eq:KIEquation} for $k\leq8$, continuing it in $k$ from the hydrodynamic value, and we compare the two cross terms with the same regulator. Unlike the hydrodynamic mode, the quasinormal mode stays underdamped at large $k$, where its frequency approaches $k$. The dispersion changes the cross term by $1.6\%$, $0.9\%$ and $0.35\%$ at $\ell_A/\beta=9.5$, $38$ and $153$, and these values change by less than $0.03\%$ between the two largest values of $k_c$ we used. We have not computed the effect of the dispersion on the covariance $Y$.

\subsection{Statements verified in specific dimensions}

Most formulas of \cref{sec:KI,sec:Interior,sec:Results} hold for symbolic $d$. A few statements were instead verified dimension by dimension, and we list them so that their status is clear. The reconstruction \eqref{eq:Debye} and the current \eqref{eq:Flux} were verified for $d=3,\dots,10$. The boundary form \eqref{eq:BoundaryFlux} of the current and the identity \eqref{eq:SpectralHorizon} were verified at several values of $(\omega,k)$ for $d=3,\dots,10$, and the components of the propagator \eqref{eq:Gbb} with the two points on different sheets for $d=3,\dots,7$. The coupling \eqref{eq:LambdaCoupling} was obtained from the gradient expansion of the master field for $d=3,\dots,10$, and in the same dimensions the metric built from the master field agrees with the linearized fluid/gravity metric. Each of these checks is a direct evaluation at fixed $d$, symbolic where the expressions involved are rational in $r$, and with numerical solutions of \cref{eq:KIEquation} where they involve the modes at nonzero frequency. The derivation of the coupling from the boosted black brane in \cref{app:BoostedBrane}, on the other hand, holds for general $d$.

The statement of \cref{sec:States} that $\sigma_*<0$ for $d\geq6$ requires $R_0>d-1$, which we have verified for $d=6,\dots,10$ (\cref{tab:R}). In these dimensions the margin $R_0-(d-1)$ is $0.58$, $1.43$, $2.43$, $3.57$ and $4.84$, and its increments grow with $d$, so that we expect it to remain positive for $d>10$, but we have not computed $R_0$ there. At $d=6$ the margin is smaller than the contribution of the half-turn term of \cref{eq:NStatic}, and the statement in $d=6$ therefore rests on the continuation \eqref{eq:InteriorRule}.

\bibliographystyle{JHEP}
\bibliography{References}

\end{document}

%% file: Local-macros.tex
 \newcommand{\LAdS}{l_{\text{AdS}}}
 \newcommand{\rH}{r_{+}}

 \newcommand{\Gin}{G_{\text{in}}}

 \newcommand{\Gout}{G_{\text{out}}}

 \newcommand{\DPlus}{\mathbb{D}_{+}}

 \newcommand{\nB}{n_{\text{B}}}

 \newcommand{\PhW}{\Phi_{\text{W}}}
 \newcommand{\MZ}{\mathscr{Z}}
 \newcommand{\Lk}{\Lambda_k}
 \newcommand{\ns}{\nu_{\text{s}}}
 \newcommand{\Zin}{\MZ_{\text{in}}}
 \newcommand{\Zout}{\MZ_{\text{out}}}
 \newcommand{\ZN}{\MZ_{\text{N}}}
 \newcommand{\rc}{r_{c}}

 \newcommand{\Sref}{\tilde{S}}
 \newcommand{\Area}{\mathcal{A}}
 
 \newcommand{\Nh}{\mathcal{N}_{h}}
 \newcommand{\rnu}{r_{\nu}}
 \newcommand{\vph}{c_{\phi}}
 \newcommand{\PoZ}{\breve{\MZ}}
 \newcommand{\KS}{K_{\text{s}}}
 \newcommand{\cpl}{\alpha}

\crefname{section}{section}{sections}\Crefname{section}{Section}{Sections}
\crefname{subsection}{section}{sections}\Crefname{subsection}{Section}{Sections}
\crefname{subsubsection}{section}{sections}\Crefname{subsubsection}{Section}{Sections}
\crefname{appendix}{appendix}{appendices}\Crefname{appendix}{Appendix}{Appendices}
\crefname{subappendix}{appendix}{appendices}\Crefname{subappendix}{Appendix}{Appendices}
\crefname{figure}{figure}{figures}\Crefname{figure}{Figure}{Figures}
\crefname{table}{table}{tables}\Crefname{table}{Table}{Tables}
\crefname{equation}{eq.}{eqs.}\Crefname{equation}{Eq.}{Eqs.}